\documentclass[%
  aps, pra, twocolumn, superscriptaddress, showkeys,
  amsmath, amssymb, nofootinbib
]{revtex4-2}

\usepackage{graphicx}
\usepackage{url}
\usepackage{dcolumn}
\usepackage{bm}
\usepackage[T1]{fontenc}
\usepackage[utf8]{inputenc}

\graphicspath{{figures/}}

\begin{document}

\title{A Decidable Cross-Window Carry Criterion for AWQPE in HHL Solving}

\author{Juqun Li, Yingqiu He$^{*}$, Ye Tian, Jiwen Wu, Huimin Li and Dong Ding$^{\dagger}$ \\[4pt]
{\normalsize\normalfont School of Science, University of Emergency Management, Beijing 101601, China}}

\date{\today}

\begin{abstract}

HHL solves linear systems to $n$-bit eigenvalue precision, $n$ being the width of the phase register: one bit of error leaves, in the eigenvalue, a relative error of the order of the precision itself, biasing the controlled rotation and being amplified in the corresponding solution component. The required $n$ is set by the condition number $\kappa$ and target accuracy $\varepsilon$. Adaptive windowed quantum phase estimation (AWQPE) lowers the coherence depth to a constant, but its cross-window stitching takes the most probable peak and borrows by sign. The peak degrades under strong dissipation; the sign test is undefined at the quantization midpoint, called rare originally but measured in 31\%--33\% of random phases. We replace this stitching by a decidable carry criterion: overlap bits turn shared bits into an algebraic constraint, and minimum-modular-distance replaces sign borrowing, so correct reconstruction rests on a condition, not a probabilistic assumption. Propositions 1--3 and Corollary 1 give the noiseless reconstruction, noisy correctability, the geometric threshold and a minimum-overlap rule; a remark bounds the number of samples. Final injection is a single-qubit rotation, so entropy growth no longer enters the locking test. Under 0--25\% depolarization the locked phase equals the quantized truth, whereas the original mis-locks throughout 0--3.0\%; a noiseless 512-point sweep lowers the mis-lock rate from 10.74\% to 0. An ablation shows overlap alone still mis-locks everywhere, the criterion alone reaches 12.5\%, and only both together reach zero. On hardware, 67 tasks on the Origin Wukong 180 hit all 12 phase conditions and give the Poisson equation's smallest eigenvalue exactly. The criterion is not specific to AWQPE: any stitching that quantizes per window and recurses on the carry admits the same argument; as classical post-processing, it layers onto existing windowed circuits.

\end{abstract}


\let\thefootnote\relax
\footnotetext{$^{*}$Co-corresponding author: heyq@ncist.edu.cn}
\footnotetext{$^{\dagger}$Corresponding author: dingdong@ncist.edu.cn}

\maketitle

\section{Introduction}

HHL is the founding algorithm for quantum linear-system solving: it extracts eigenvalues by quantum phase estimation, applies a controlled rotation on an ancilla to invert them, and uncomputes, encoding the solution back into amplitudes \cite{ref1}. For well-conditioned sparse matrices the cost grows only logarithmically with dimension. The price lies in the form of the output: the solution remains a quantum state, and unless a later task needs only aggregate properties, that speedup cannot be realized \cite{ref1}. The principle has been demonstrated optically with four qubits, at a scale limited to $2\times2$ \cite{ref2}. In the NISQ era, improvements follow two routes \cite{ref3,ref4}. One subtracts from the circuit: pruning controlled networks \cite{ref4}, reducing the precision dependence \cite{ref5}, or unifying such operations as a quantum singular-value transformation \cite{ref6}. The other bypasses deep inversion and turns to variational linear solvers (VQLS) \cite{ref7}. Hardware constraints weigh more heavily: NISQ devices lack full error correction, usable qubits and coherence times are both limited \cite{ref8,ref9}, and surface-code overhead remains prohibitive \cite{ref10}. HHL's inversion in turn rests on deep phase estimation and uncomputation; mapped onto a physical circuit, it must sustain multi-controlled rotations and long-range entanglement within a single window, and decoherence and gate error corrupt exactly the phase accuracy it needs. Before fault-tolerant hardware arrives, only the compilation layer is open to change. Outside linear algebra, the same near-term setting has also motivated quantum-inspired heuristics such as quantum genetic algorithms, which have been applied to combinatorial optimization problems, for instance siting emergency supply distribution centers \cite{ref35}.

Quantum phase estimation (QPE) is the subroutine from which HHL extracts eigenvalues \cite{ref11}, but a single implementation grows rapidly in depth with precision. Dobšíček et al. introduced iterative phase estimation (IPE), reading the phase bit by bit with one ancilla \cite{ref12}; Kimmel et al. and Svore et al. improved its robustness under gate error and its classical post-processing \cite{ref13,ref14}; Zhang et al. estimated ground-state properties with short-depth circuits and classical post-processing, and gave the cost under constraints on precision and spectral gap \cite{ref15}. Shukla and Vedula built on this line to propose adaptive windowed quantum phase estimation (AWQPE). The phase register is cut into a set of non-overlapping windows, each evolved and measured at short depth independently, and the global phase is reconstructed by stitching on the classical side. Both the number of coherent qubits and the single-run coherence depth therefore fall, while the windows run in parallel \cite{ref16}. The framework was later applied to modular quantum factorization \cite{ref17}, whose merge rule is an equality check on the overlap bits, valid only when the phase is rational, its denominator being the period sought. AWQPE in this paper denotes this framework.

For HHL, the value of AWQPE is that it turns the second step, a single pass over $n$ phase bits, into windows of $\omega$ bits each. The single-window coherence depth decouples from the precision bit count, windows run in parallel, and the cost shifts from coherence time to classical sampling; phase estimation thus becomes possible on devices limited by coherence time. Lower depth does not by itself make the results trustworthy. The limitations lie in two places: classical post-processing and the quantum--classical interface. The first appears as cross-window stitching that takes the most probable peak, with no algebraic relation imposed between windows, so that the quantization residual of a low-order window propagates upward and accumulates into a global mis-lock (a reconstruction that misses the quantized truth). The equality check on overlap bits \cite{ref17} presupposes a rational phase, whereas HHL's phase comes from an eigenvalue and is continuous; that check does not hold under this condition. A further failure path lies at the quantization midpoint: when the fractional part of the phase is exactly 0.5, the sign test loses its definition, a case the original work evades with a special chunk and describes as rare \cite{ref16}. Reproducing that algorithm, we measured this case in 31\%--33\% of random phases (Sec. 4.5.3). The second place is the interface: the entropy increase at final injection is not isolated, and under strong depolarization the locking correctness of AWQPE is unprotected, so that the advantage of depth compression is hard to realize. These gaps determine whether AWQPE is merely a tool for depth truncation or an architecture that can support solving under strong dissipation.

The question therefore becomes: under what condition can exact reconstruction still be guaranteed? AWQPE decouples single-window depth from the precision bit count and supplies a complete stitching procedure; it is an available path for HHL on NISQ devices. But it carries a premise, and without that premise HHL cannot take the path. Rather than work around this premise, we replace the criterion at its core. The cross-window carry criterion is rewritten so that stitching on the classical side turns from a statistical judgment into a decidable one. By decidable we mean that the criterion returns a definite answer at every step, with no threshold to tune. The criterion sits at the second step of the HHL flow, phase estimation; the proposed scheme delivers a quantum estimate of the inverse eigenvalue together with cross-window phase locking, leaving solution synthesis to the classical side. Our evidence covers two segments, phase estimation and the injection interface: the first tests the correctness of cross-window carry reconstruction, the second the entropy isolation at injection.

We do three things for this step. (1) Architecture: following the head-to-tail overlap layout of Ref. \cite{ref17}, we turn the overlap region from a checking redundancy into a cross-window algebraic constraint, so that mutually independent windows become a constrained chain; the cost is about 1.5 times in both window count and classical sampling. (2) Criterion: the cross-window carry goes from a sign decision to minimum-modular-distance minimization, and the quantization midpoint no longer needs special treatment. Propositions 1 and 2 characterize noiseless exact reconstruction and noisy correctability, and identify the starting window as the only link outside error protection. Proposition 3 casts the correctable reading set as the interior of a Voronoi cell in modular-distance space, with a half-width set by the overlap alone; Corollary 1 turns this into a rule for the minimum overlap, and a remark bounds the number of samples. The criterion does not depend on the specific construction of AWQPE: its proofs use three structural facts only, so anything satisfying them qualifies, and AWQPE is one instance (Sec. 3.3). (3) Interface: the final injection becomes a single-qubit rotation, and entropy growth at the injection end no longer enters the solution vector. Not all three contribute equally. The ablation shows that overlap alone still mis-locks everywhere and the criterion alone reaches only 12.5\%, so the criterion is the source of the gain. Taken together, the quantum-side coherence depth on the $4\times4$ benchmark falls from 741 to 54 layers and the peak qubit count from 7 to 4. Simulations cover $n=4$ to 12 and 0--25\% depolarization; the hardware run completes 67 tasks on the Origin Wukong 180 (Secs. 4.1 and 5.1).

\section{Theoretical basis}

\subsection{Quantum linear-system solving (HHL)}

In the HHL framework the solution of $Ax=b$ is encoded as $|\psi\rangle=\sum_j(\beta_j/\lambda_j)|u_j\rangle$, where $A$ is the coefficient matrix, $x$ the vector sought, $b$ the known right-hand side, $\lambda_j$ and $|u_j\rangle$ the eigenvalues and eigenvectors of $A$, and $\beta_j$ the expansion coefficients of $b$ in the eigenbasis \cite{ref1}. The mathematics proceeds in four steps: state preparation, encoding $b$ as $|b\rangle$; phase estimation (QPE), extracting the eigenvalues $\lambda_j$; a controlled rotation, whose angle is set by the inverse eigenvalue and which performs the inversion; and uncomputation. Together they give Eq. (1):

\begin{equation}
|0\rangle \xrightarrow{R_y} \sum_j \beta_j |u_j\rangle |\lambda_j\rangle
\left( \frac{C}{\lambda_j}|1\rangle
+ \sqrt{1-\frac{C^2}{\lambda_j^2}}\,|0\rangle \right).
\end{equation}

In Eq. (1), $|0\rangle$ is the initial state and $R_y$ a single-qubit rotation about $y$, its angle set by $\lambda_j$ read from the phase register, $\theta_{\mathrm{eff}}=2\arcsin(C/\lambda_j)$. In the circuit this rotation is controlled by the phase register, i.e. a multi-controlled rotation (Fig.~1a). Both $|0\rangle$ and $|1\rangle$ belong to the same ancilla; after the rotation it sits in a superposition of the two branches, and projection onto $|1\rangle$ leaves the remaining registers in a state proportional to $A^{-1}|b\rangle$. The constant $C$ normalizes the rotation: $C\le\min|\lambda|$ guarantees a real angle, and its value affects only the post-selection probability, not the structure of the solution state \cite{ref1}. We write this angle $\theta_{\mathrm{eff}}$; the final injection is a single-qubit $R_y$ through it.

The gate complexity of standard HHL is $O(\kappa^2\log N/\epsilon)$, with $N$ the dimension, $\kappa$ the 2-norm condition number and $\epsilon$ the precision. A smaller $\epsilon$ demands a longer coherence time, and the controlled evolution $U=e^{iAt}$ requires higher powers $U^{2^j}$, $n$ being the number of precision bits, which soon exceeds what hardware can sustain. A typical use of HHL is the linear system left by discretizing a partial differential equation; Sec. 4.6 tests the proposed scheme on the one-dimensional Poisson equation.

Against these four steps we state our coverage. State preparation uses the initial state supplied by the benchmark. Phase estimation is where we intervene, through the cross-window carry decision (Sec. 3). The controlled rotation no longer runs as a multi-controlled cascade: the inversion angle is looked up on the classical side from the $n$-bit estimate and injected into the ancilla by a single $R_y$. Uncomputation is dropped, since each window is measured as it is read. Steps three and four require a coherent register, which is incompatible with per-window measurement; solution closure is treated at the end of Sec. 4.6, and the route to a complete solve is sketched in Sec. 6.

\subsection{Adaptive windowed quantum phase estimation (AWQPE)}

As a short-depth realization of phase estimation for HHL, AWQPE cuts the $n$-bit phase register into control blocks of width $\omega$ (the original allows unequal widths \cite{ref16}; we take them equal), evolves and measures each block at short depth, and stitches the readings bit by bit on the classical side. The count of coherent qubits falls from $n$ to $\omega$, the single-run depth to a constant, and the windows can run in parallel, a response to the twin constraints of coherence time and qubit count on NISQ devices. Stitching has three steps, Eqs. (2)--(4): take the most probable peak in each window, flag ambiguity against a threshold, and borrow from low to high order.

\begin{equation}
b_j = \arg\max\nolimits_{t} C_j(t),
\end{equation}

\begin{equation}
b_j = \begin{cases}
        \min(t_1^*,t_2^*) \bmod 2^{\omega} & \text{if } C_j(t_2^*)/C_j(t_1^*) > \tau \\
        t_1^* & \text{otherwise}
      \end{cases},
\end{equation}

\begin{equation}
b_j' = (b_j - c_{j+1}) \bmod 2^{\omega},
\end{equation}

Here $b_j$ is the reading of window $j$, $C_j(t)$ the frequency of reading $t$ over $t=0,\dots,2^{\omega}-1$, $t_1^*$ and $t_2^*$ are the most probable reading and the second most probable reading, respectively, and $\tau$ the ambiguity threshold ($0.9$ in the original). When the ratio of the second peak to the first exceeds $\tau$ the reading is called ambiguous, and the periodic minimum of the two is taken, which makes $0$ and $2^{\omega}-1$ adjacent in the modular sense \cite{ref16}. These rules follow the original method; we do not restate its end-window exception or the detail of the periodic value.

Here $b_j'$ is the corrected value of $b_j$, and $c_{j+1}$ the most significant bit of the adjacent higher-order window; correction runs window by window from low to high order \cite{ref16}. This sign decision is precisely what Sec. 3 replaces.

\subsection{Depolarizing channel}

A gate-level depolarizing channel describes the statistical average of transient control error during a gate operation. The single-qubit channel $\varepsilon_{1q}$ (error rate $p_1\approx 0.1p_2$) and the two-qubit channel $\varepsilon_{2q}$ (error rate $p_2$) read

\begin{equation}
\varepsilon_{1q}(\rho) = (1-p_1)\rho + \frac{p_1}{3}\sum_{k\in\{X,Y,Z\}} \sigma_k \rho \sigma_k,
\end{equation}

\begin{equation}
\varepsilon_{2q}(\rho) = (1-p_2)\rho + \frac{p_2}{15}\sum_{i=1}^{15} P_i \rho P_i.
\end{equation}

In Eqs. (5) and (6), $\rho$ is the density matrix and $p_1,p_2$ the gate error rates. $X,Y,Z$ are the single-qubit Pauli operators, and $\sigma_k$ with $k\in\{X,Y,Z\}$ is one of the three; for two qubits, $P_i$ with $i=1,\dots,15$ runs over the 15 two-qubit Pauli basis elements other than the identity \cite{ref11}. A multi-controlled rotation carries $k=n+1$ qubits in the standard-HHL circuit and uses the same form with the normalization $1/(4^{k}-1)$, at error rate $2p_2$. Let $D$ be the total physical basis depth. The final state $\rho_{\mathrm{out}}$ is the channel composed layer by layer over depth $D$, with $\rho_{\mathrm{ideal}}$ the ideal state, $\varepsilon_{\mathrm{gate}}$ the gate-level channel and $\prod$ the ordered product, $\varepsilon_{\mathrm{gate},1}$ being applied first:

\begin{equation}
\rho_{\mathrm{out}} = \prod_{d=1}^{D} \varepsilon_{\mathrm{gate},d}(\rho_{\mathrm{ideal}}).
\end{equation}

By Eq. (7), at the standard-HHL depth and without architectural truncation or classical feedback, the system state degrades exponentially to the maximally mixed state ($I/2^n$), and all coherence information is lost.

\section{Criterion and implementation of the cross-window carry}

All our changes sit at the second step of the HHL flow, phase estimation. The stitching chain of Sec. 2 has a structural gap: the windows do not overlap, so no cross-window prior can be built, and once the phase lands on the quantization midpoint of a low-order window the carry has nothing to take it up. The dense sweep of Sec. 4 confirms that such failures occur without noise. Under strong dissipation, purely statistical post-processing no longer holds; adjacent windows must be coupled logically. The strategy has two steps. First, leave overlap bits in the layout so that the same phase bits are observed twice and stitching acquires an algebraic basis. Second, replace sign borrowing by minimum-modular-distance minimization, taking from the candidate interval the solution closest to what the overlap constrains. Both steps touch only classical post-processing: the circuit is unchanged and the cost moves to the classical side. Their form does not depend on the window width, the overlap or the stride; what changes is the criterion, not a parameter; Sec. 3.3 argues why it transfers. The role of clamping (the snap of a reading to the nearest lattice point) shifts with noise: in the noiseless case it only fixes the ordering at the quantization midpoints of the windows, and only with noise does it turn to correction.

\subsection{Overlap-window construction for HHL phase estimation}

\subsubsection{Algebraic constraint of the spatial overlap region}

When the phase does not fall on the quantization midpoint of a low-order window, the original and the proposed AWQPE have the same quantum-side accuracy; the difference lies in classical post-processing. The proposed scheme keeps the cross-window prior through overlap, so that clamping can still recover the carry at such a midpoint. We therefore adopt an overlap-window mapping with an algebraic constraint. Let the local window width be $\omega$, the overlap $o$ and the stride $s=\omega-o$. As defined in Eq. (8), window $w$ covers the phase-bit set $I_w$, with $i$ counted from the most significant bit over the integers:

\begin{equation}
I_w = \{\, i \in \mathbb{Z} \;\mid\; w s \le i < w s + \omega \,\}.
\end{equation}

Each window of Ref. \cite{ref16} is built from $m>1$ control qubits; here $\omega$ denotes the width (the original's $m$). One evolution then reads several phase bits in parallel, which is why two bits of width cost no precision. We follow the head-to-tail overlap layout introduced in Ref. \cite{ref17} (originally for modular factorization), but turn the overlap region from a consistency check into a cross-window algebraic constraint. The construction has three steps. The phase register slides in windows of width $\omega$, keeping $o$ overlap bits between neighbors and a stride $s=\omega-o$. Each window is then evolved and measured independently at short depth. The overlap bits are therefore observed twice, and the two observations form the algebraic constraint across windows, letting a low-order result serve as prior for a high-order one. The design keeps the windows independent while giving the clamping of Sec. 3.1.2 a deterministic basis.

In the $4\times4$ resource benchmark the parameters match the underlying physical circuit: window width $\omega=2$, overlap $o=1$, stride $s=1$. This allocation keeps the quantum algorithm at constant coherence depth (about 18 layers) while letting adjacent windows, say $w$ and $w+1$, share an $o$-bit algebraic constraint boundary. The depth is compiled from the basis gate set of Sec. 4.1. The circuits appear in Fig. 1.

\begin{figure*}[t]
  \centering
  \includegraphics[width=\textwidth]{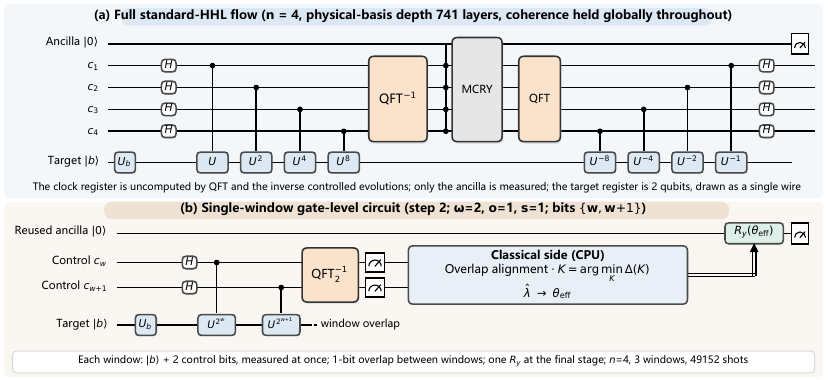}
  \caption{Circuit comparison of the two flows. (a) Complete standard-HHL flow at $n=4$: 741 physical-basis layers with coherence held globally; the clock register is uncomputed by the inverse QFT and the reverse controlled evolutions, and only the ancilla is measured. (b) Gate-level single window of the proposed scheme ($\omega=2$, $o=1$, $s=1$): the target $|b\rangle$ and two control bits are evolved and measured at once, the one-bit overlap shared with the neighbouring window is exploited on the classical side, and a single $R_y(\theta_{\mathrm{eff}})$ closes the injection. For $n=4$ the three windows take 49152 shots in total.}
\end{figure*}

\subsubsection{Cross-window carry decision: sign borrowing and minimum modular distance}

Stitching proceeds from the bottom up. The lowest-order window (the starting window) is reconstructed first; its prior region is empty, its reading needs no external prior, and its value directly serves as prior for the higher windows. Thereafter each stride aligns the overlap bits of the current window with the low-order result already fixed, on the phase lattice; when a carry conflict appears, the minimum-modular-distance rule pulls the observation back to the nearest legal lattice point, and no error is passed upward. The final accuracy of the global phase thus rests on the starting window, whose sampling is set by the target confidence. Higher windows have an overlap prior available and need markedly less depth. The recursion runs from low to high order as in Ref. \cite{ref16}; the difference is that the original triggers a single-bit borrow by a per-window ambiguity flag, whereas we search that integer, the carry $K$, by minimum modular distance under the overlap constraint.

We now write the criterion as an explicit decision rule. After the high-probability peak state of each window is extracted, we move bitwise rounding out of the serial stitching susceptible to depolarization contamination and perform the minimum-modular-distance check on the classical side based on the overlap bits. Let $\theta_{\mathrm{prev}}$ be the phase already reconstructed from the low-order windows; the unknown high-order integer within the current stride is $K\in[0,2^{s}-1]$, and its ideal target in the current window is Eq. (9):

\begin{equation}
\mathrm{target}(K) = (\theta_{\mathrm{prev}} + K)\,2^{o}.
\end{equation}

On the $2^{\omega}$-periodic phase lattice the system measures, by Eq. (10), the geometrically shortest distance between the observed reading $V_w$ and each candidate target:

\begin{equation}
\begin{split}
\Delta(K) = \min\bigl\{&\,(V_w-\mathrm{target}(K))\bmod 2^{\omega},\\
&\,(\mathrm{target}(K)-V_w)\bmod 2^{\omega}\bigr\}.
\end{split}
\end{equation}

Solving this, the algorithm takes the candidate with the smallest modular distance as the stitching point and updates the global phase, constraining a high-order observation by low-order data already fixed, and removing the phase ambiguity left by local shot noise:

\begin{equation}
\hat{K} = \arg\min\nolimits_{K} \Delta(K), \qquad
\theta_{\mathrm{new}} = (\theta_{\mathrm{prev}} + \hat{K})/2^{s}.
\end{equation}

A hat marks a quantity the algorithm selects or reconstructs; an unhatted symbol is a candidate value or a known true value.

Equations (9)--(11) give our carry decision; the difference from Ref. \cite{ref16} lies in how the carry is decided. Ref. \cite{ref16} keeps bitwise rounding plus borrowing, correcting or not according to the sign of the phase fraction relative to 0.5. The limitation is in that sign test: when the fractional part is exactly 0.5, the phase sitting midway between two lattice points, greater and less fail together. The original evades this with a special chunk and reports that the uncorrected bit is wrong with probability about 50\% \cite{ref16}. We replace the sign test by minimum modular distance: overlap bits squeeze the carry candidates $K$ into the $2^{s}$ targets of Eq. (9), the modular distance of Eq. (10) takes the place of the sign comparison, and the recursion of Eq. (11) stays defined at a fractional part of exactly 0.5, where the argmin returns one of the two adjacent carries; by Proposition 1 either is a legal quantization of the phase. The reading is offset by half a lattice point, below the half-width $2^{o-1}$. The midpoint thereby becomes a benign ambiguity settled by the rounding rule.

Overlap and stride together set the constraint strength: more overlap tolerates a larger deviation, at the cost of window count and classical overhead rising linearly; a larger stride weakens the prior and degrades the criterion to purely statistical stitching. One principle governs the choice: take the smallest overlap that still anchors the carry, its quantitative form given by Corollary 1. The experiment and reconstruction flow appear in Fig. 2.

\begin{figure*}[t]
  \centering
  \includegraphics[width=\textwidth]{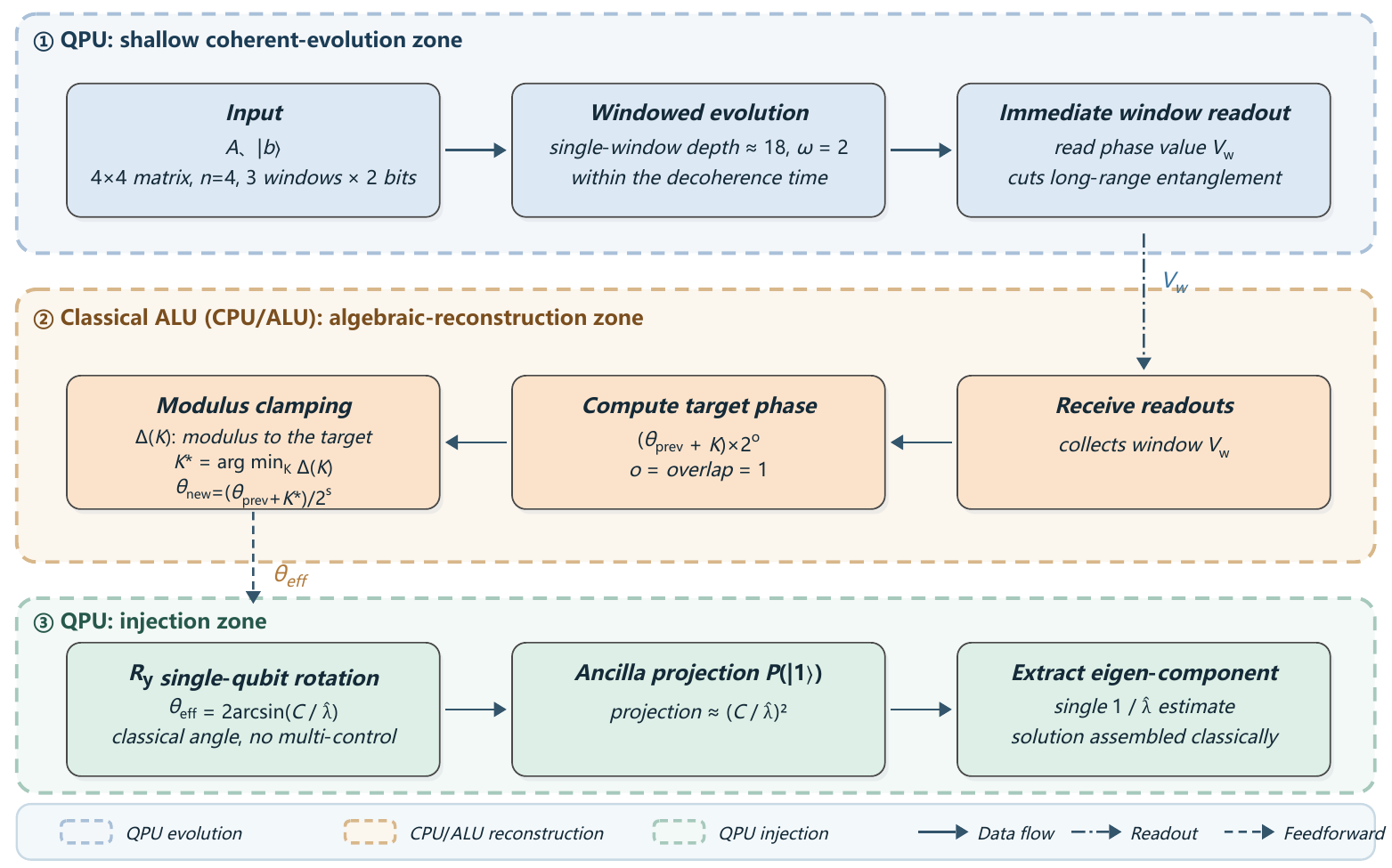}
  \caption{Experimental flow.}
\end{figure*}

\subsubsection{Final injection: single-qubit rotation and entropy isolation}

The previous two sections established how the phase is estimated; this section describes how it is delivered. The final stage of the original AWQPE sends the phase reading back into the controlled-evolution chain, and decoherence at the injection end leaks laterally along the control line into the amplitude of the solution vector. We replace it with a physically isolated single-qubit rotation: the eigenvalue estimate is read out on the classical side, and an $R_y$ through the angle of Eq. (1) is applied to the single qubit reused after each window, whose projection rate is then measured.

The change has three consequences. First, the injection passes through no controlled cascade, so the peak qubit count does not grow with precision, falling from 7 to 4 on the $4\times4$ benchmark. Second, the entropy increase at the injection end lands only on this ancilla and does not enter the reading distribution of the phase register, so the locking test of Sec. 3.4 is not contaminated; this is why Sec. 4.3 can see the entropy rise to 0.994 while locking stays fixed. Third, the price is a post-selection probability falling as the square of the ratio between the normalization constant and the eigenvalue, about 0.89\% in our instance (Sec. 4.6); this is intrinsic to the existing algorithm and independent of the precision of phase estimation. Counting that factor into the total cost leaves the comparison intact: our instance has a single eigencomponent, so the post-selection factor is the same for both algorithms, and on a depth-times-expected-repetitions basis both sides are multiplied by about 112 ($1/0.0089$), leaving the 741:54 depth ratio unchanged. Post-selection raises the absolute numbers, not the relative advantage.

\subsection{Exact reconstruction of the HHL phase without noise}

Noiseless reconstruction is exact, but its exactness depends on the readout condition. We state that condition as a testable proposition and use it to delimit where exactness holds. For HHL a phase error of one bit shifts the inversion angle as a whole and the solution fails, so what is required is an exact reconstruction, not closeness in the sense of a mean error.

\subsubsection{Noiseless exact reconstruction}

\textbf{Proposition 1.} Let the window width be $\omega$, the overlap $o$ and the stride $s=\omega-o$ (the benchmark takes a 2-bit width and a 1-bit overlap; the proposition itself holds for any values), with a window count $W=(n-o)/(\omega-o)$ chosen so that $W$ is an integer and the windows tile the $n$ phase bits exactly. Each window reads its ideal peak $V_w$, the most probable result without noise. Then for any phase $\theta\in[0,1)$ the recursion of Eq. (11) gives $\theta_{\mathrm{new}}$ equal to the $n$-bit quantization of $\theta$, $\lfloor 2^n\theta+0.5\rfloor/2^n$, taken modulo 1, so that a full-scale phase near 1 wraps to 0 and is equivalent to 1.0. The only exception is a fractional part of $\theta\cdot2^n$ equal to exactly $1/2$, where $\theta_{\mathrm{new}}$ may take either legal quantization neighbor (the rounding of the formula places it on the upper lattice point). The recursion ends at the global phase estimate, the window index running from the starting window (lowest order, $w=W-1$) down to 0. 

Taking the ideal peak is equivalent to Ref. \cite{ref16} in the limit of large shot number, so the proposition is a conditional deterministic statement and guarantees nothing about the readout probability. It differs from Ref. \cite{ref16} in three respects: that work is asymptotic in $n$ and high-probability in success, whereas ours holds for finite $n$; it assumes that the midpoint never occurs, whereas we admit it and let both branches be legal; and its induction is abbreviated, whereas we give the full induction for overlapping windows.

\emph{Proof.} Ref. \cite{ref16} guarantees that each window attains a locally optimal approximation; its cross-block consistency applies to non-overlapping windows, whereas our windows overlap and the stitching uses Eqs. (9)--(11), so the induction must be redone. We prove only the increment that $\Delta(K)$ clamping adds over ``take the probability peak plus per-block borrowing''. The induction invariant is that the reconstructed phase $\theta_{\mathrm{prev}}$ equals the quantization of $\theta$ at the current scale. The starting window has no reconstructed neighbor and an empty prior region, so its reading is the quantized value of the bits it covers and the initial $\theta_{\mathrm{prev}}$ is exact. Assume $\theta_{\mathrm{prev}}$ exact after window $w$; the overlap bits of the next window then squeeze the carry candidates $K$ into the $2^s$ targets of Eq. (9), spaced exactly $2^o$ lattice points apart. Under the ideal peak the true $K$ makes the modular distance of Eq. (10) uniquely minimal among the $2^s$ candidates (the minimum need not be zero), so $\theta_{\mathrm{new}}$ is exact and no error accumulates into later windows. The exception is again a fractional part of $1/2$: the starting window reads midway between two adjacent lattice points, the two are equally probable, and $\theta_{\mathrm{new}}$ takes either neighbor, both legal rather than a mis-lock. The proposition was checked by exact integer enumeration: zero mis-lock at every point of a $2\times10^{5}$-point odd-prime grid for $n=4,6,8,10,12$ with $\omega=2,o=1$ and for several configurations with $\omega=3,4$; at the quantization midpoints (enumerated at $n=4,6,8,10$, 16/64/256/1024 in number) the output is always one of the two adjacent lattice points, never a third value.

\subsection{Correctable range of the HHL phase with noise}

This section gives the correctable range. Within the original AWQPE framework the single-window distribution follows a squared Dirichlet kernel, whose convergence bound is given by the Hoeffding inequality \cite{ref18}: $\Pr(|\nu/M-q|\ge\xi)\le2\exp(-2M\xi^2)$, with $\nu$ the count of the peak in $M$ samples and $q$ its true probability. Below the 6.0\% depolarization set here, irreversible relaxation of long-lived coherence toward the maximally mixed state $\rho=I/2^n$ lowers the peak and raises the entropy of the distribution; but as Sec. 4.3 shows, the peak still prevails at the 25\% level with a 30.6\% relative majority, so the maximum-count rule has not itself failed. Reconstruction breaks down because the original stitching carries no cross-window constraint: noise makes a window reading depart from the truth with some probability, and such a departure enters the global phase directly. To delimit the physical boundary of the proposed scheme in extreme regimes we model the channel as depolarizing, a component tested jointly by the simulations of Sec. 4 and the hardware of Sec. 5. Circuit and criterion follow Sec. 3.1; only the channel model changes.

\subsubsection{Improvement of phase drift by modular-distance checking}

Over the 0--6.0\% range used here (justified in Sec. 4.1), the state relaxes irreversibly toward the maximally mixed state ($\rho=I/2^n$). Standard HHL must complete $2^n$ controlled evolutions within a single coherent chain, and the control circuit leaves no room for fault tolerance (a particular $V$-conjugate gate can be controlled only by a $C^2$ circuit), so a small depolarizing perturbation is amplified along the entanglement chain. Modular-distance checking offsets this entropy increase by an algebraic constraint: when noise drives the window wavefunction away from its theoretical peak, the low-order boundary supplied by the overlap bits $o$ remains valid, and even after a bit flip the periodic distance $\Delta(K)$ pulls the drift back to the nearest legal lattice point. The algorithm therefore need not depend, as variational schemes such as VQLS do, on classical optimization that is prone to barren plateaus \cite{ref7,ref19}.

\subsubsection{Criterion of noisy correctability}

\emph{Notation.} A superscript $*$ marks a quantity fixed uniquely by the true phase; for an unmarked symbol the meaning is supplied by the context. Let $\mathbf{V}=(V_0,\dots,V_{W-1})$ be the reading vector and $V_w$ its $w$-th component; $K_w$ the carry of window $w$ chosen by minimum modular distance (Eq. (10)), written $\hat{K}$ in Eq. (11), its correct value marked $K_w^*$; $\theta_w$ the phase of that window, taken as it enters the window; $\Delta(K)$ the modulo-$2^\omega$ cyclic distance of Eq. (10); $\mathrm{dist}(\cdot,\cdot)$ the minimum modular distance between two points on the $2^\omega$-periodic lattice; $E_w$ the correctable reading set of a non-starting window $w$, namely the readings for which the argmin returns the correct carry uniquely; and $M$ the number of samples. Here argmin means the minimum over all candidate carries, $2^s$ in number, $s$ being the stride. Finally $\delta$ is the modular distance, in lattice points, from a window reading to the target of the correct carry, and $\delta_{\max}$ its upper bound.

\textbf{Proposition 2.} Let the true phase determine uniquely the correct path $K_w^*$ of the $\Delta(K)$ recursion and the phase sequence $\theta_w^*$ along it ($w=0,\dots,W-1$, each window's phase taken as it enters the window), the starting window (lowest order, $w=W-1$) needing no reconstructed prior and giving the initial $\theta$ directly from its reading. Then the reading vector $\mathbf{V}$ is reconstructed exactly if and only if (i) the starting window reads correctly, $V_{W-1}=V_{W-1}^*$; and (ii) for every other window $w<W-1$ the reading $V_w$ still makes the modular-distance minimization return the correct carry, $\arg\min_K \mathrm{dist}\bigl(V_w,(\theta_w^*+K)2^o\bigr)=K_w^*$. At a quantization midpoint the path is not unique; Proposition 1 already treats both branches as legal, so such cases lie outside the premise here. Clause (ii) is evaluated window by window in decreasing $w$: once the preceding windows hold, the reconstructed phase equals the true one, so the argmin computed against the true phase is the one the algorithm performs. If a window carry departs, the bits that window fixes are pinned by the wrong carry and the true value lies outside the candidate set of every later window, so no later step can make it up; both conditions are therefore necessary as well.

\emph{Proof.} Sufficiency: if (i) and (ii) hold, the recursion path coincides window by window with the correct path, the update sequence of $\theta$ is the same, and Proposition 1 gives exact reconstruction. Necessity: suppose the argmin at some window $w$ departs from $K_w^*$. Then $\theta$ leaves the correct path from that step and the targets of later windows shift with it. Since $\Delta(K)$ is a deterministic map with no backtracking, and each window makes a locally optimal choice from the low-order prior already reconstructed, a departure of the prior translates the later targets as a whole. Modular minimization then guarantees only local correctness relative to that prior, and the deviation freezes at that bit. Quantitatively, a carry off by one at window $w$ offsets the phase there by one lattice point; each later window divides again by $2^s$, so at the last window the offset is the single-step deviation divided by $2^{s(w+1)}$. Since $o\ge1$ we have $s(w+1)\le sW=n-o\le n-1$, so the offset is at least twice the quantization step and cannot be absorbed by rounding: the binary expansion of the global phase changes at the bit belonging to that window, and the final estimate differs from the quantized truth. The starting window in (i) is the origin of the recursion and takes no part in choosing $K$, so it lies outside the protection of $\Delta(K)$ and must read correctly.

Proposition 2 replaces the ideal-peak condition of Proposition 1 by a decidable condition, preservation of the $K$ path. Any deviation that does not change the choice of $K$ is absorbed by later contraction; only a deviation that changes it mis-locks. Each non-starting window therefore has a correctable reading set $E_w$, whose geometry is given by Proposition 3 (its half-width grows as a power of two with the overlap), so the set does not vary monotonically with precision. The starting window is a single point of failure: it supplies the initial $\theta$ as $V_{W-1}/2^\omega$, and any deviation enters the final result directly, unprotected. Numerically the probability margin of the starting window at $n=6$ (0.015) is even smaller than at $n=12$ (0.596), so the fragility of scaling is phase-specific rather than universally worsening with $n$. The failure probability can be bounded jointly from the per-window distributions through Hoeffding, $P(\text{mis-lock})\le P(\text{starting window wrong})+\sum_w p(K\text{ departs in window }w)$, each term controlled by the difference $R_w$ between the largest single-point probabilities inside and outside the correctable set, of the form $(W-1)\exp(-MR_w^2/2)$ with $M$ samples. Numerically, at $n=12$ every window has $R_w\ge0.363$, and the joint bound at 16384 samples gives a failure bound of about $\exp(-1.1\times10^3)$, below the double-precision floor (about $10^{-308}$) and hence machine zero, consistent with the zero mis-lock of the noisy simulations in Sec. 4.

The criterion addresses a stitching rule, not a particular implementation: the proofs of Propositions 1--3 use three structural facts only. Adjacent windows share at least one bit, so that the targets have a definite algebraic relation. Each unit of carry translates the targets linearly by a fixed step, so that the Voronoi boundary always falls midway between two targets with a half-width of half a step. And the candidate carries are unique modulo, so that the argmin returns a unique value. None of the three involves the specific width, overlap or stride, so for any stitching that quantizes per window and recurses on the carry, satisfying these three, the induction and the geometric argument carry over unchanged and the criterion applies at once; AWQPE is one instance. Ref. \cite{ref17} applies the same layout to modular factorization: there the phase is rational, an ideal reading falls exactly on the target with zero modular distance, and the criterion is satisfied automatically, so that a bitwise equality check suffices. HHL's phase is continuous, the modular distance is nonzero, and only then does the criterion become necessary. A rational phase is therefore the trivial case of the criterion.

This transferability has empirical support beyond the five settings from $n=4$ to 12 at width 2 and overlap 1. The verification of Proposition 1 also covers $n=6$ at width 3 and overlap 2, $n=9$ at width 3 and overlap 1, and $n=10$ at width 4 and overlap 2. The last two have stride 2, unlike the stride 1 of our benchmark, and all show zero mis-lock. The boundary is equally clear: IPE is bit-serial with no cross-window sharing and fails the first condition, while Bayesian methods replace the discrete carry by a global posterior over continuous parameters and fail the third; neither lies in the range of the criterion, and their deviations are not of the kind treated here. For this paper, a 2-bit width with a 1-bit overlap is merely one choice of values that lets the partition of Eq. (8) tile the $n$ phase bits.

\subsubsection{Geometry of the correctable reading set}

\textbf{Proposition 3.} Condition (ii) of Proposition 2 is equivalent to a geometric threshold. With the other windows ideal and $w<W-1$, the correctable reading set $E_w$ of window $w$ is exactly the interior, boundary excluded, of the Voronoi cell of the correct carry $K_w^*$, with a half-width of $2^{o-1}$ lattice points; clamping returns $K_w^*$ uniquely if and only if $|\delta|<2^{o-1}$, where $\delta=\mathrm{dist}(V_w,\mathrm{target}(K_w^*))$. At $|\delta|=2^{o-1}$ the two candidates tie and the branch is undetermined, yet the result remains a legal neighbor.

\emph{Proof.} By Eq. (9) adjacent targets are always $2^o$ apart, so the nearest neighbor of $K_w^*$ also lies at $2^o$; the boundary falls midway between two targets and the half-width is $2^{o-1}$. This lattice count depends on the overlap alone, while the absolute phase tolerance scales with the width $\omega$. The reading lies in the cell and the argmin returns $K_w^*$ uniquely are the same condition, namely (ii) of Proposition 2; if several windows deviate at once, each is counted through the joint bound of Proposition 2.

Two kinds of ambiguity must not be conflated. The tie at $|\delta|=2^{o-1}$ arises from reading drift and is a genuine tie at the boundary of the cell. The quantization midpoint (fractional part of $\theta\cdot2^n$ equal to $1/2$) instead makes the starting-window reading ambiguous and yields one legal neighbor from each branch; modular minimization still returns uniquely, and the defect of the midpoint lies in quantization rounding, not in the modular distance.

\textbf{Corollary 1 (minimum overlap).} Let the upper bound on single-window drift be $\delta_{\max}$, given either by the measured maximum over $M$ samples or by the quantile at which the cumulative probability outside $E_w$ reaches $1-\alpha$, with $\alpha$ the significance level. Then $o_{\min}=\min\{o\ge1:2^{o-1}>\delta_{\max}\}$. Since the stride must be positive, $o\le\omega-1$ and the half-width is bounded by $2^{\omega-2}$; if $\delta_{\max}$ reaches this bound, $\omega$ must first be raised to $\lfloor\log_2\delta_{\max}\rfloor+3$, the smallest integer above $\log_2\delta_{\max}+2$, before $o$ is fixed. We take a 2-bit width and a 1-bit overlap, giving a half-width of one lattice point. By Propositions 2 and 3, zero mis-lock means that no window's carry departs and every offset stays below the half-width; all four bands from 0 to 6\% with 20 repetitions each show zero mis-lock, so the offset bound is below one lattice point and the minimum overlap is 1. At $n=12$ with 8192 samples the largest offset is 0.5 lattice points, the reading falling on a quantization midpoint, which leaves half a point for noise drift.

\emph{Remark.} $\delta_{\max}$ and the margin $R_w$ are two independent measures. The first is the largest measured offset over $M$ samples or a quantile of it; the second bounds, through Hoeffding, only the probability that the mode of that window falls inside the correctable set, and is not a deterministic bound on the offset. $R_w$ is $\max_{v\in E_w}P(v)-\max_{v\notin E_w}P(v)$; since the algorithm takes a single-point mode, a set difference would underestimate it. At $n=12$ every window has $R_w\ge0.363$, and the joint bound at 16384 samples gives a failure bound of about $\exp(-1.1\times10^{3})$, below the double-precision floor and zero in the computation.

\subsection{Evaluation measures for HHL phase estimation}

We define the first two of the three measures here. The phase-locking success rate asks whether the reconstructed phase equals the quantized truth: where $\theta_j=\lambda_j/8\in[0,1)$ is the true phase of test instance $j$, $\hat{\theta}_j$ its reconstructed phase, $Q_n(\theta)=\lfloor 2^n\theta+0.5\rfloor/2^n$ the $n$-bit quantization of $\theta$ (the quantized eigenvalue being $8Q_n(\theta)$), $I(\cdot)$ the indicator, and $N_p$ the number of test phases. On non-midpoint phases this measure is equivalent to the optimal $n$-bit approximation in Ref. \cite{ref16} (Sec. 4.5). The normalized Shannon entropy is taken from the window distribution before injection:

\begin{equation}
P_{\mathrm{lock}} = \frac{1}{N_p}\sum_{j}I\bigl(\hat{\theta}_j = Q_n(\theta_j)\bigr),
\end{equation}

\begin{equation}
H_{\mathrm{norm}} = -\frac{1}{\omega}\sum_i p_i\log_2 p_i,
\end{equation}

Here $p_i$ is the frequency of outcome $i$ in a window measurement and $\omega$ the width of that window; dividing by $\omega$ normalizes entropies of different widths to $[0,1]$, allowing comparison across spectral structures and noise bands. The third measure is the target-state probability, the frequency with which the ancilla projects onto the single-qubit excited state after final injection, given directly by Eq. (1); it serves only as a cross-check and does not enter the locking decision. Section 4.5 also uses the circular distance $\mathrm{dist}(\hat{\theta},\theta)=\min_{k\in\mathbb{Z}}|\hat{\theta}-\theta+k|\in[0,\tfrac{1}{2}]$ and its mean over test phases; a uniform 4-bit rounding error gives 1/64, an independent random guess 1/4.

\section{Simulations}

This section first gives the platform and the resource mapping (Secs. 4.1 and 4.2), then tests in turn whether the criterion holds under strong noise (4.3), whether it depends on the matrix spectrum (4.4), which step the gain comes from (4.5), and whether the scheme can serve an actual solve (4.6). The comparison with the original AWQPE runs through the section, with the mis-lock rate and the normalized entropy as the common measures.

\subsection{Simulation platform and benchmark}

Experiments use Qiskit AerSimulator \cite{ref20} as the main backend, with the Qiskit ecosystem \cite{ref20,ref21,ref22} for construction and calibration. The basis gate set is restricted to $\{h,x,p,cx,ry,mcry,id\}$, and every multi-controlled rotation is decomposed into a low-level cascade so that the real gate-level cost shows. Readout depends on the architecture: standard HHL measures the ancilla projection rate and inverts it for the eigenvalue, whereas the proposed scheme measures the reading distribution of each window and merges across windows for the global phase. The benchmark is the HHL instance $Ax=b$, with $A$ a $4\times4$ symmetric Toeplitz kernel and the right-hand side the first basis vector. The noiseless baseline uses statevector to suppress dissipation, comparing compiled basis depth and peak qubit count, and is reproduced independently on the Origin full-amplitude virtual machine; the noisy baseline uses the normalized Shannon entropy to characterize dissipation. We choose $\theta=0.1327$ because the failure is reproducible: the phase sits just above a 2-bit quantization midpoint, so the original AWQPE mis-locks even without noise and loses the carry first once noise is present, and the two schemes can be compared on the same instance without assuming equivalence between instances. Noise spans 0--6.0\%, one to six times the two-qubit gate error rate of current superconducting hardware (about 1\%, Sec. 5.1); the simulations also cover 0--25\% and four spectral structures, to locate the boundary of the method itself.

Both simulation and hardware construct controlled phase gates from a known eigenphase rather than simulating a Hamiltonian; Ref. \cite{ref27} reports a systematic gap between model and hardware noise on superconducting devices. The test therefore covers window partition, cross-window carry and modular clamping, with the physical realization of controlled evolution replaced by phase injection at a known value. The superposition collapses to a single branch at the first window measurement, and a general input is synthesized on the classical side by spectral weight (Fig. 2).

All measures come from probabilistic sampling; each band is sampled independently 5 to 30 times, with 16384 shots per circuit, and reported as mean and standard deviation, with Tables~\ref{tab:1}--\ref{tab:4} listing means and Table~\ref{tab:5} single tasks, outliers retained. The three measures divide as follows: the locking success rate is primary and is not contaminated by the injection noise floor; the normalized entropy is auxiliary, taken before injection, for comparison across spectra and noise bands; the target-state probability is only a cross-check and is truncated by the noise floor.

\subsection{Resource mapping and scaling}

In the ideal noiseless case the resource mapping of the three architectures appears in Figs. 3(a) and 3(b). At $n=4$ standard HHL reaches 741 layers, while the original AWQPE and the proposed scheme come to 36 and 54 layers when windows are counted in series; both have a single-window circuit of 18 layers, independent of $n$ under the known-phase injection convention. The difference in magnitude does not come from window truncation. Of the 741 layers of standard HHL, 42 belong to phase estimation, about 656 to the controlled rotation and 43 to the inverse QPE. All 54 layers of the proposed scheme belong to phase estimation, which is 12 layers more than the 42 of standard QPE. The difference comes from moving the inversion off the quantum side: the injection angle is fixed by a classical table lookup, and the inverse QPE is dropped because each window is measured. What window truncation buys is the qubit count and the option of mid-circuit measurement. The cost falls on the classical side: shots rise from 16384 for standard HHL to 49152, and a single stitch takes about $2.8\,\mu\mathrm{s}$ as measured, including peak extraction and the $\Delta(K)$ search, executed once after all windows are collected and occupying no coherence window. The total classical cost is $O(nM+n2^{\omega})$, linear in window count and exponential in width. The proposed scheme measures at every window, which breaks the entanglement chain, so the quantum side becomes a serial call of three independent modules.

\begin{figure*}[t]
  \centering
  \includegraphics[width=0.82\textwidth]{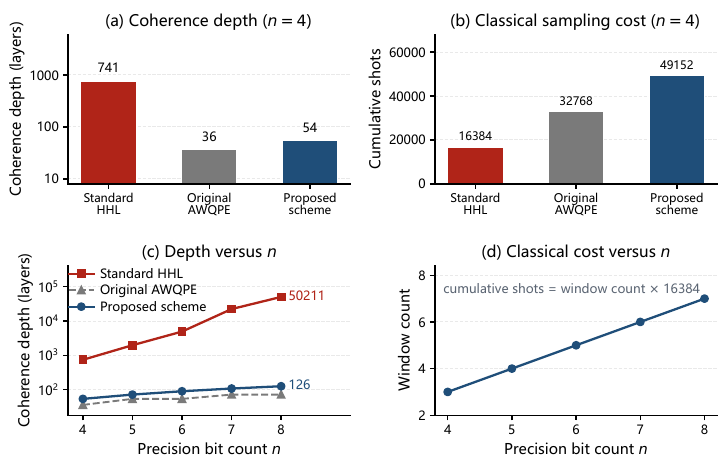}
  \caption{Resource mapping and scaling. (a) Coherence depth in physical-basis layers at $n=4$: 741 for standard HHL, 36 for the original AWQPE and 54 for the proposed scheme, the AWQPE values counting windows in series. (b) Cumulative shots at $n=4$: 16384, 32768 and 49152. (c) Depth versus precision bit count $n$; the single-window circuit stays at 18 layers, so the quantum-side depth of the proposed scheme grows with the window count only. (d) Window count versus $n$; the cumulative shots are the window count times 16384.}
\end{figure*}

The depth reduction is a structural gain rather than a special case of $n=4$. Raising the precision bit count from 4 to 8 takes standard HHL to 50211 layers on the quantum side, whereas the single-window circuit of the proposed scheme stays at 18 layers independent of $n$. The quantum-side depth therefore grows only linearly with window count, reaching 126 layers at $n=8$. The difference between the two AWQPE versions comes likewise from window count (72 layers for 4 windows in the original, 126 for 7 in ours), and all the added shots fall on the classical side (Table~\ref{tab:1}); Figs.~3(c) and 3(d) plot the two trends across $n$. Table~\ref{tab:1} lists only standard HHL and the two AWQPE versions. We use the precision bit count $n$ rather than the matrix dimension as the independent variable: dimension sets only the state-register width, whereas depth is set by $n$ and the window partition. Going from $4\times4$ to 1$6\times1$6 moves the smallest eigenvalue of the symmetric Toeplitz kernel only from 1.0619 to 0.9178 (the zero-padded extension of the same kernel), so the spectral parameters barely move; classical dimension may serve as a cross-check, but as an independent variable it supports no meaningful resource comparison. Iterative, robust and fast phase estimation \cite{ref12,ref13,ref14} act on feedback and on error scaling respectively, and are not the same comparison as the cross-window carry stitching here.

\begin{table}[htbp]
  \caption{Scaling comparison at $n=8$. Depths are quantum-side values in layers; a single window is 18 layers.}
\label{tab:1}
  \small
  \setlength{\tabcolsep}{3.5pt}
  \begin{ruledtabular}
  \begin{tabular}{lccc}
  Metric ($n=8$) & Std.\ HHL & Orig.\ AWQPE & Proposed \\
  \hline
  Coherence depth & 50211 & 72 & 126 \\
  Window count & 1 (global) & 4 & 7 \\
  Cumulative shots & --- & 65536 & 114688 \\
  \end{tabular}
  \end{ruledtabular}
\end{table}

This scaling law sets the boundary of the architectural gain. A fully coherent implementation grows the depth doubly with $n$: the generic angle table has $2^n-1$ branches, and each multi-controlled rotation decomposes further into a CNOT cascade. An arithmetic synthesis could compress this to a polynomial, but we fix the same direct-expansion convention, both sides use the same phase-injection method, and the comparison is internally consistent. We do not split that traversal; we move it off the quantum side as a whole, fixing the injection angle by a single classical lookup and leaving only phase estimation and single-qubit injection on the quantum side. The single-window depth thereby decouples from $n$. The divergence between the fully coherent implementation and the proposed scheme as $n$ grows is the most direct evidence for trading classical sampling time against quantum coherence space. In the qubit dimension the trade is equally clear. From $n=4$ to $n=12$, the highest precision verified here, the peak coherent qubit count of standard HHL rises from 7 to 15 (12 phase, 2 state, 1 ancilla). A single window of ours stays at 4 (2 phase, 2 state) and does not grow with precision.

\subsection{Noise-locking robustness and entropy--locking decoupling}

In a strongly depolarizing channel standard HHL collapses quickly through cascaded error, and merely lowering the entropy by mid-circuit collapse does not by itself guarantee locking. The proposed scheme instead offsets the entropy increase with a minimum-modular-distance constraint, which yields a survival bound under strong dissipation (Table~\ref{tab:2}). This section and Sec. 4.4 are exclusionary tests within the experimental flow, showing respectively that a rise in entropy does not enter the locking decision and that the conclusion does not depend on a single spectral structure; the incremental evidence over the original AWQPE is concentrated in Sec. 4.5. The physical boundary of the three architectures appears in Fig. 4.

\begin{figure*}[t]
  \centering
  \includegraphics[width=0.73\textwidth]{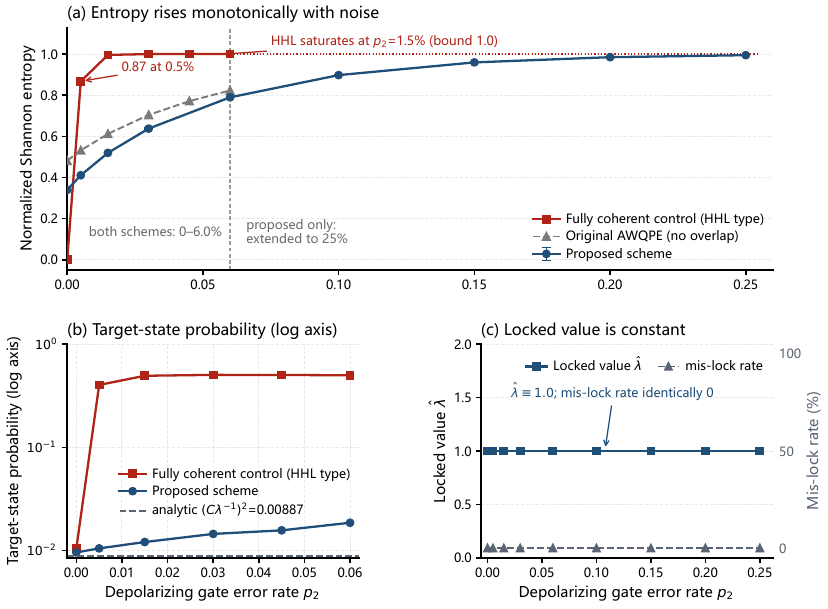}
  \caption{Entropy, target-state probability and entropy--locking decoupling under depolarizing noise. (a) Normalized Shannon entropy versus gate error rate for the three architectures, measured up to the 25\% limit for the proposed scheme; the fully coherent HHL-type control saturates at 1.5\% at about 0.996, close to the maximally mixed upper bound of 1.0, and beyond 6\% is drawn as a dotted line along that bound without extrapolation, while the original AWQPE is measured only to 6\%. The vertical dashed line at 6.0\% marks the end of the range common to all three; only the proposed scheme continues to 25\%. The proposed scheme rises monotonically and stays below the control. (b) Target-state probability on a logarithmic axis, with the analytic value $(C/\lambda)^2=0.00887$ as reference. (c) Locked value and mis-lock rate of the proposed scheme over 0--25\%: the locked value stays at 1.0 and the mis-lock rate at 0.}
\end{figure*}

The normalized entropy of Eq. (13) compares slopes, not intercepts: without noise the baseline of the proposed scheme is already higher (Sec. 4.4), yet it reaches only 0.52 at 1.5\% and 0.79 at 6.0\%, whereas standard HHL has already climbed to 0.996 at 1.5\%, close to the maximally mixed bound. The usable range of standard HHL ends below 0.5\%, and our comparison is aimed precisely beyond it. In Fig. 4(a) the entropy curves of the original AWQPE and the proposed scheme nearly coincide, which shows that noise tolerance comes mainly from mid-circuit collapse; yet the original still mis-locks on this instance, so a lowered entropy is not the same as correct locking, a distinction the ablation of Sec. 4.5 settles. The target-state probability serves only as a cross-check (Fig. 4(b)): 0.019 at 6.0\%, of the same order as the analytic value 0.00887 weighted by the eigenspectrum, but that band is already dominated by an injection noise floor of about 1.86\%, so deeper bands use entropy instead.

If locking were decided from a statistical peak, its reliability would fall with peak height, so we must first confirm that it is not contaminated by the entropy increase. The comparison between the original AWQPE and the proposed scheme takes 0--6.0\% as the main range; here we push the error rate to 25\% as a limit test of the proposed scheme alone. Over 0 to 25\% depolarization we sample the same instance 30 times, recording both $\lambda$ and the entropy: across the whole range $\lambda$ is identically 1.0 and the mis-lock rate identically zero, while the entropy rises monotonically from 0.340 to 0.994. The entropy nears saturation while locking stays fixed because entropy measures the spread of the distribution whereas the peak depends only on the relative majority: under the depolarizing model with nine two-qubit gates the correct peak still prevails with about a 30.6\% relative majority at 25\%, and the normalized entropy of 0.994 matches the measurement. The decoupling has a premise: the decision is taken from the deterministic collapse of the phase reading, not from the post-injection amplitude. Were the ancilla projection used instead, the entropy increase would contaminate the decision signal as well (Fig. 4(c)).

\emph{Note:} the original AWQPE stops at the phase layer and has no final amplitude injection, so its target-state probability is not compared.

\begin{table*}[t]
  \caption{Depth reduction and survival under noise ($n=4$, 6.0\% gate error).}
\label{tab:2}
  \small
  \setlength{\tabcolsep}{3.5pt}
  \begin{ruledtabular}
  \begin{tabular}{lccc}
  Metric ($n=4$, 6.0\% noise) & Standard HHL & Original AWQPE & Proposed \\
  \hline
  Coherence depth & 741 layers & 36 layers & 54 layers \\
  Window count & 1 (global) & 2 & 3 \\
  Cumulative shots & 16384 & 32768 & 49152 \\
  Locking success & --- & all wrong in 0--3.0\%; 11/20 at 6.0\% & 100\% \\
  Normalized entropy & $\approx$1.000 (saturated) & 0.823 & 0.789 \\
  Target-state prob. & $\approx$0.5 (degenerate) & --- (no injection) & 0.019 \\
  \end{tabular}
  \end{ruledtabular}
\end{table*}

\subsection{Spectral robustness}

This section tests whether the conclusion depends on a single matrix kernel. Final injection carries a noise floor (Sec. 4.3), so we use the normalized entropy before injection instead. Four symmetric Toeplitz kernels take smallest eigenvalues of about 1.06 (baseline), 0.71 (near-ill-conditioned), 1.71 (large diagonal) and 0.71 (strong coupling, $\kappa\approx3.5$), at error rates of 0, 1.5\%, 3.0\% and 6.0\% with five repetitions each. One dimension extension is added, from $4\times4$ to $8\times8$ (the state register from 2 to 3 qubits), with a smallest eigenvalue of 0.889.

Across four spectral structures, two precision settings and two dimensions, the conclusion does not move with spectral position. Whenever noise is nonzero, the normalized entropy of the proposed scheme lies below that of standard HHL, with a minimum gap of 0.12 at 6.0\% (Table~\ref{tab:3}). The entropy rises monotonically with noise and never saturates, and the locked value always equals the quantized truth at the given precision (Fig. 5). The entropy of standard HHL is nearly insensitive to the spectrum and saturates at 1.5\%, its collapse set by cascaded depth; the proposed scheme grows more slowly under every spectrum because window truncation cuts the long-range entanglement chain. The entropy curve of the non-overlapping original AWQPE falls in the same range yet mis-locks on this instance. A lowered entropy is not correct locking (Sec. 4.5).

\begin{table*}[t]
  \caption{Robustness across four spectral structures (6.0\% noise).}
\label{tab:3}
  \small
  \setlength{\tabcolsep}{3.5pt}
  \begin{ruledtabular}
  \begin{tabular}{lccc}
  Metric (four spectra, 6.0\%) & Standard HHL & Original AWQPE & Proposed \\
  \hline
  Normalized entropy & $\approx$1.0 (spectrum-independent) & 0.82--0.90 & 0.79--0.88 \\
  Locking success & --- & mis-locks at 6.0\% & 100\% \\
  \end{tabular}
  \end{ruledtabular}
\end{table*}

\begin{figure*}[t]
  \centering
  \includegraphics[width=0.82\textwidth]{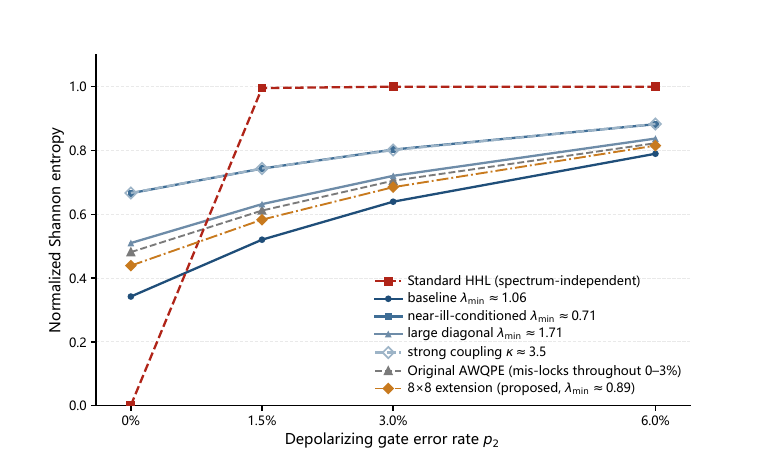}
  \caption{Locking robustness under four spectral structures and an $8\times8$ dimension. Normalized Shannon entropy before injection versus depolarizing error rate for the proposed scheme (four Toeplitz kernels plus a denser-kernel $8\times8$ extension), the non-overlapping original AWQPE, and the standard-HHL control. The control is spectrum-independent and saturates at 1.5\%; the proposed scheme stays below it at every nonzero error rate, whereas the original AWQPE, with an entropy in the same range, mis-locks throughout 0--3\%. The near-ill-conditioned and strong-coupling kernels differ by at most 0.002 in entropy at every error rate and are drawn as filled squares and as open diamonds on a dashed line, so the two nearly coincide. The noiseless entropy lies above the roughly 0.001 of standard HHL, which is the price of mid-circuit collapse. The kernels here are symmetric Toeplitz; in our encoding a matrix enters the circuit only through two scalars, its dimension and the state-qubit count, so the $4\times4$ and $8\times8$ cases share the same 18-layer single-window depth and the same noise-robustness mechanism.}
\end{figure*}

At 12-bit precision the quantum-side depth is 198 layers, still an integer multiple of the single-window count; $\Delta(K)$ clamping stays exact window by window through 11 levels of recursion, giving a reconstruction of 1.0625. The gain is uneven, concentrated at the seventh bit: for $n\le6$ the quantized truth is still 1.0 (5.8\% away from the true 1.0619), it falls to 0.056\% once the seventh bit enters (about two orders of magnitude) and saturates thereafter for lack of higher significant bits in this phase. The noiseless mean entropy falls from 0.341 to 0.288 and does not worsen with window count. Noiseless locking gives the same reconstruction on two independent backends, Qiskit and the Origin full-amplitude virtual machine. On the noisy side, pushing the Qiskit Aer depolarizing channel from 1.5\% to 6.0\%, the 11-level recursion at $n=12$ shows zero mis-lock in 20 samples per band, as at $n=8$. The longer stitching chain is therefore not amplified by noise.

\subsection{Gain over the original AWQPE and its attribution}

The gain the criterion brings needs attribution: does it come from the cross-window constraint the overlap bits supply, or from the modular clamping itself? This section reproduces the original algorithm as a baseline under the same conventions, then switches on each change in turn and watches where the gain falls.

\subsubsection{Reproduction and calibration of the original AWQPE}

We reproduce the original AWQPE following the method of Ref. \cite{ref16} (bit allocation [2,2], ambiguity threshold 0.9, LSB-to-MSB carry correction), calibrating against a worked example in that work; the resulting 0.3125 agrees with the original. The measure is Eq. (12), without final injection and hence free of the noise floor; the reconstruction is taken from the quantization lattice, equivalent to the optimal $n$-bit criterion of Ref. \cite{ref16} on non-midpoint phases, and the two agree on all 16 legal lattice points (Sec. 4.5.3). To rule out a single-point accident we sweep 512 points over $[0,1)$ for our instance ($\theta=0.1327$), a single 4096-shot sample per point, and calibrate point by point against an unwindowed 4-bit QPE, which serves as the gold standard.

The result [Fig. 6(a)] gives zero mis-lock for the proposed scheme over the 512-point sweep: away from the 16 quantization midpoints every reconstruction equals the quantized truth, and by Proposition 1 the midpoint readings are legal by construction rather than mis-locks. The original AWQPE mis-locks 55/512 (10.74\%) under the same sweep, already without noise, all 55 points hugging the midpoint of the 2-bit window reading and none lying elsewhere. The gain therefore comes from carry recovery rather than noise suppression: over 0.5\% to 12\% noise the mean circular distance of the proposed scheme stays at 1/64, the mean quantization error of a 4-bit lattice, while the original is 2.4 to 2.7 times larger [Fig. 6(c)].

\begin{figure*}[t]
  \centering
  \includegraphics[width=0.82\textwidth]{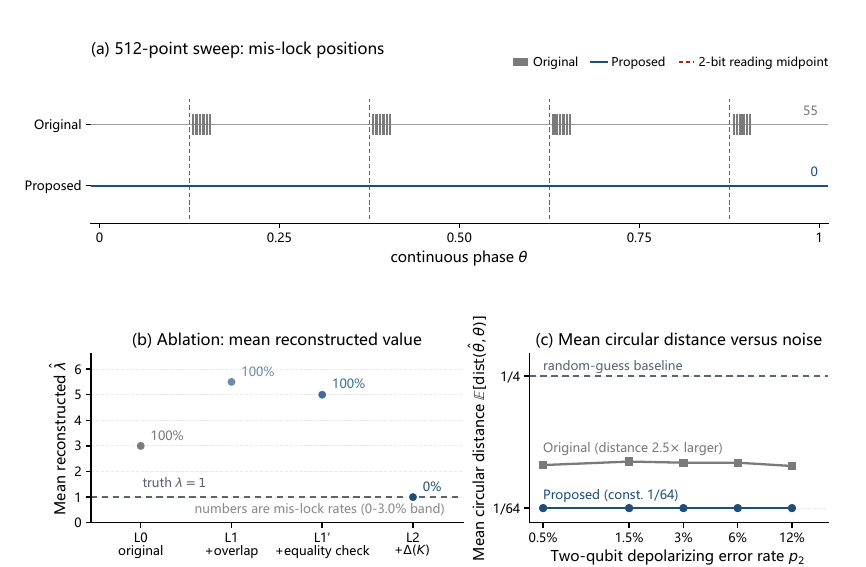}
  \caption{Locking results of the original AWQPE and the proposed scheme. (a) Mis-lock positions over the noiseless 512-point sweep (a single 4096-shot sample per point), drawn as a raster: one row per scheme, one tick per mis-locked phase point. The upper row (original AWQPE) shows 55 mis-locks in four contiguous clusters (14, 14, 14 and 13 points) that hug the midpoints of the 2-bit window reading (red dashed lines); the lower row (proposed scheme) carries no tick, its mis-lock count being zero. The 16 quantization midpoints of the 4-bit phase, where Proposition 1 admits either neighbor, are not drawn individually: the proposed scheme returns the quantized value at all of them, so none is counted as a mis-lock. Over the whole phase axis the mis-lock count falls from 55 to 0 (100\% lower) and the rate from 10.74\% to 0, all 55 of them being removed. (b) Four-step ablation: adding overlap (L1) or switching to the equality check (L1$'$) leaves the reconstructed values at 5.5 and 5.0, far from the truth 1; only L2, with $\Delta(K)$ clamping, returns to 1.0. Numbers beside the points are mis-lock rates (0--3.0\% band). (c) Mean circular distance versus two-qubit depolarizing error: the proposed scheme stays at the noiseless quantization bound 1/64 and the original is 2.4--2.7 times larger (labeled 2.5$\times$); neither degrades with noise; the dashed line at 1/4 is the random-guess level.}
\end{figure*}

\subsubsection{Stepwise ablation and localization of the gain}

To locate the source of the difference we take the original AWQPE as baseline (L0) and switch on each change in turn (configurations in Table~\ref{tab:4}). L1 introduces overlapping windows (overlap $o=1$) but keeps stitching at the lowest bit of each window peak, with no modular search and no carry correction. L1$'$ replaces this with the check of Ref. \cite{ref17}, ordering candidates by the joint product of per-window probabilities when they are not unique. L2 adds $\Delta(K)$ clamping, searching $K\in[0,2)$ for each window. The four configurations sample the same instance ($\theta=0.1327$, our $\lambda_{\min}$, 4-bit target $\lambda=1.0$) 20 times each at zero noise and at 1.5\%, 3.0\% and 6.0\%; final injection takes no part in the locking decision.

The ablation locates the gain at the clamping step [Fig. 6(b), Table~\ref{tab:4}]. Adding overlap alone (L1), or handing the overlap bits to the equality check (L1$'$), leaves the success rate at 0\% as for L0 (mean reconstructed values 5.5 and 5.0, likewise far from 1.0): overlap supplies a constraint but no criterion. With three windows there are 64 combinations, and the 28 that pass the check fold back to cover all 16 lattice points, so the candidate set is the full set and nothing orders it. Only L2, where clamping takes over from the sign decision, lifts the success rate to 100\%. Mis-lock in the low-noise bands is systematic (none of the 20 repetitions differs), and the occasional 11/20 of L0 at 6.0\% is a randomization by-product, not an improvement in noise tolerance. A rescan over the 12 phase lattice points confirms this: L1 succeeds at two points and L1$'$ at one, whereas L2 gives 100\% at all 12 in both bands.

The comparison shows that a constraint without a criterion is not enough. Whether a criterion without a constraint works requires a separate cross-check: on the noiseless full grid, keeping the L0 window circuit and replacing only the post-processing by $\Delta(K)$ gives a 12.5\% mis-lock rate, above the 11.11\% of carry correction; $n=6$ and $n=8$ give 15.6\% and 16.4\%, again above their own 12.85\%. The reason is that two non-overlapping readings leave an ambiguity: when the low window reads 1 and the high window reads 2, the phases 0.125 and 0.375, a quarter apart, produce the same pair of readings, and carry correction and $\Delta(K)$ lock onto opposite branches. A cross-window constraint can come only from the overlap bits; once adjacent windows share a phase bit the combination of readings is no longer ambiguous, and $\Delta(K)$ does not create that constraint by itself. Together the two comparisons say that overlap supplies the legality of the candidates and clamping their uniqueness, and neither alone suffices.

\begin{table*}[t]
  \caption{Two-factor comparison of overlap and criterion. L0--L2 are 20 samples each; the second row is the cross-check on the noiseless full grid.}
\label{tab:4}
  \small
  \setlength{\tabcolsep}{3.5pt}
  \begin{ruledtabular}
  \begin{tabular}{lccc}
  Overlap & Criterion & Mis-lock rate & Mean recon. value \\
  \hline
  none & peak $+$ sign borrow (L0) & 100\% (0--3.0\% band) & 3.0 \\
  none & $\Delta(K)$ clamping (cross-check) & 12.5\% / 15.6\% / 16.4\% ($n=4/6/8$) & --- \\
  yes, $o=1$ & naive stitching (L1) & 100\% & 5.5 \\
  yes, $o=1$ & equality check (L1$'$, after Ref.~\cite{ref17}) & 100\% & 5.0 \\
  yes, $o=1$ & $\Delta(K)$ clamping (L2) & 0\% & 1.0 \\
  \end{tabular}
  \end{ruledtabular}
\end{table*}

\subsubsection{Comparison of conventions and the source of mis-lock}

The conclusion here cannot be compared directly with Ref. \cite{ref16} without first aligning conventions. The original characterizes precision by an error-probability bound and a success probability, whereas we report the fraction of phases whose circular distance exceeds half an LSB; the original uses thousands of scenarios and over a million random phases, whereas we use deterministic grids. Per-configuration counts come from $N_p=16/64/256$ tilings of $[0,1)$; the comparison below uses a 200003-point grid whose denominator is an odd prime, so that no divisibility alignment with the lattice can occur. Under our convention the original AWQPE mis-locks 11.11\% at allocation [2,2], and 12.85\% for 2-bit tilings at $n=6,8,10$, with no decay in precision; all six configurations of the proposed scheme give 0. With the 16 quantization midpoints excluded as legal by Proposition 1, the proposed scheme mis-locks nowhere, while the original mis-locks 55/496 = 11.09\% on the non-midpoint points of the 512-point grid; this is consistent with the 11.11\% of the odd-prime grid, which contains no midpoint, so the two grids corroborate each other.

The comparison also gives the quantitative source of the original's mis-lock. Ref. \cite{ref16} classifies a chunk whose phase fraction is exactly 0.5 as statistically highly rare \cite{ref16} and, when it occurs, trades a two-run perturbation for certainty \cite{ref16}. Reproducing the algorithm line by line over 200,000 random phases, we find the case triggered at a stable 31\%--33\%, with mis-lock entirely concentrated there (35.7\%--39.1\%) and identically zero otherwise; the overall rate is the product of the two, about 11\%--13\%, matching the 11.11\%/12.85\% of the odd-prime grid. The two-run fallback is therefore indispensable for about a third of all phases. Clamping removes the difficulty structurally: the midpoint no longer needs to be evaded but becomes a benign ambiguity settled by the rounding rule (Propositions 1 and 3), at the sole cost of going from two windows to three, 1.5 times the shots.

One further layer needs stating, without which the two conclusions look contradictory. Reference \cite{ref16} compares AWQPE with standard QPE at $n=10$ under the window allocation $[4,3,3]$, using the mean circular-distance error and the success rate over four channels (bit flip, phase flip, bit-plus-phase and depolarizing), and finds AWQPE more noise-robust on every channel, with a higher crossover point. That conclusion characterizes statistically averaged accuracy, which cannot be exchanged for our hit criterion: a mean error near zero can coexist with a vanishing hit rate, because a $\pm1$-lattice jitter in every window cancels in the average. The two studies therefore answer different questions: Ref.~\cite{ref16} gives the statistically averaged accuracy under stochastic channels, whereas we ask whether a single readout hits the correct lattice point. Within the same architecture, the original stitching criterion fails to hit at any phase in the 0--3\% band, while the replacement remains correct up to 25\%. The two results are therefore complementary rather than contradictory.

\subsection{A typical HHL application: the Poisson equation}

A typical use of HHL-type algorithms is a linear system obtained by discretizing a partial differential equation. Take the Poisson equation (steady heat conduction, electrostatic potential), discretized by central differences in $d$ dimensions with $N_g$ interior points per dimension and Dirichlet boundaries. The matrix is a Kronecker sum of one-dimensional matrices, with eigenvalues given by Eq.~\eqref{eq:poisson} \cite{ref23,ref24}. Being symmetric positive definite, its 2-norm condition number is their ratio, $\kappa=\cot^2[\pi/(2(N_g+1))]$: the dimension $d$ cancels, so the condition number is set by $N_g$ alone and is independent of spatial dimension. Two conveniences follow. First, the difficulty of phase estimation depends only on $N_g$: three or five dimensions are as ill-conditioned as one at the same $N_g$, so we verify in one dimension at $N_g=3,4,7$ and the conclusion extrapolates to any dimension without repeating per dimension. Second, once normalized to the benchmark phase, every dimension and grid has the same phase to estimate, so circuit and post-processing need not change with dimension. The matrix has a clear physical origin and its eigenvalues can be checked analytically, and $\kappa$ grows quadratically with $N_g$ and is sensitive to phase-estimation precision, which makes it a suitable test instance.

\begin{equation}\label{eq:poisson}
\begin{split}
\lambda_{\min}&=2d(N_g+1)^2\Bigl[1-\cos\tfrac{\pi}{N_g+1}\Bigr],\\
\lambda_{\max}&=2d(N_g+1)^2\Bigl[1+\cos\tfrac{\pi}{N_g+1}\Bigr].
\end{split}
\end{equation}

The Poisson matrix is normalized so that $\lambda_{\min}$ matches the benchmark 1.0619, equivalent to scaling the source strength; normalization absorbs the matrix difference into a single overall scaling, so the same circuit is reused. Multiplying back each scaling factor gives $\lambda_{\min}$ at $N_g=3,4,7$ (9.372583, 9.549150, 9.743420), and the reconstructions at $n=4,8,12$ all agree with the quantized truth at that precision (1.0000 at $n=4$, 1.0625 from $n=8$ on). At the depth needed to read $\lambda_{\min}$, the complete standard-HHL circuit grows from 741 to 50211 layers as precision rises, with the phase-estimation segment contributing 42 and 90 layers. One window of the proposed scheme remains at 18 layers, about 2790 times shallower at $n=8$; the depth advantage therefore persists on this real matrix. The injection success probability is bounded by $(C/\lambda_{\min})^2$, about 0.89\% here, an intrinsic cost of the existing algorithm \cite{ref1,ref25,ref26}.

One further interface needs stating. We deliver an $n$-bit estimate of the eigenvalue; entering step 3 still requires writing its inverse coherently as a controlled rotation angle and, in step 4, uncomputing, both excluded by per-window measurement. The feasible closure is on the classical side: for matrix classes with an analytic spectrum (Toeplitz kernels and the Poisson matrix both qualify), the eigenbasis and eigenvalues have closed forms, so substituting the estimate into the summation returns the solution vector, with a fidelity of 0.99998 for the $4\times4$ instance at $n=8$. A general dense matrix needs an $O(N^3)$ diagonalization, so this step is limited to structured matrices.

\section{Hardware experiments}

Section 4 established three conclusions in simulation: clamping gives zero mis-lock under 0--25\% depolarization; the ablation locates the source of the gain; and in the scaling study the single-window circuit does not grow with precision while the quantum-side depth grows only linearly with window count. This section puts the same circuit and post-processing on hardware to test whether these conclusions hold under a real error structure. The clamping item can be tested completely only on hardware: in noiseless simulation the peak of each window always falls on a quantization lattice point, $K$ is mostly 0, and the correction capability does not show.

\begin{figure*}[t]
  \centering
  \includegraphics[width=0.55\textwidth]{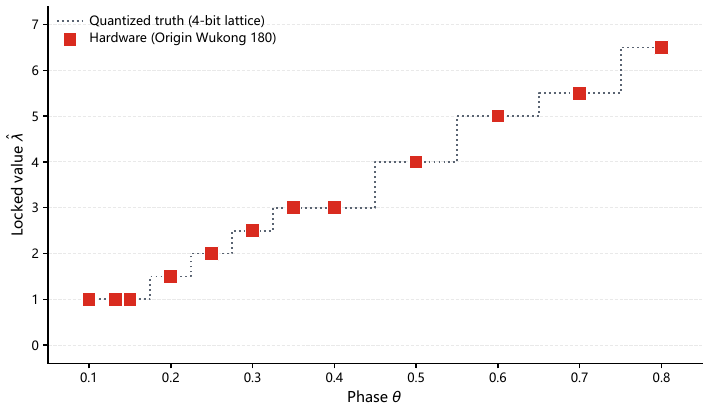}
  \caption{Locking results at the 12 phase points on hardware. Squares are the reconstruction from the Origin Wukong 180, the vertical axis being the reconstructed eigenvalue $\hat{\lambda}=8\hat{\theta}$; the dotted staircase is the 4-bit quantized truth, plotted on the eigenvalue scale as $8\lfloor 16\theta+0.5\rfloor/16$, with the phase normalized as $\theta=\lambda/8$: the factor 8 converts phase to eigenvalue and $16=2^{4}$ is the 4-bit lattice, so the two are kept separate rather than cancelled. All 12 points return their quantized value, ten of them lying off the 4-bit lattice.}
\end{figure*}

\begin{table*}[t]
  \caption{Summary of the core hardware experiments.}
\label{tab:5}
  \footnotesize
  \setlength{\tabcolsep}{3.5pt}
  \begin{ruledtabular}
  \begin{tabular}{lccc}
  Experiment & Window peak readings & Merge $\rightarrow$ recon. & Mean entropy \\
  \hline
  main ($n=4$) & 00/01/10 & $\Delta(K)=[0,0]\rightarrow1.0000$ & 0.683 \\
  contrast ($n=4$) & 01/10 & bit-order corrected $\rightarrow$ 3.00 & --- \\
  scaling ($n=8$) & 0,1,2,0,0,1,2 & $\Delta(K)=[0,0,0,1,0,0]\rightarrow1.0625$ & 0.616 \\
  phase scan (12) & three windows per point & all twelve hit & --- \\
  scaling ($n=12$) & 0,1,2,0,0,1,2,0,0,0,0 & $\Delta(K)=[0,0,0,1,0,0,0,1,0,0]\rightarrow1.0625$ & 0.699 \\
  \end{tabular}
  \end{ruledtabular}
\end{table*}

\subsection{Platform and task scale}

To recheck these conclusions under a real error structure, the experiments were run on the Origin Wukong superconducting quantum computer through the Origin Quantum cloud platform. The machine has 180 computational qubits and 251 couplers, with single-qubit gate fidelity 99.9\% and two-qubit 99\% \cite{ref28}; the family has previously demonstrated an error-detecting logical gate set \cite{ref29}, and whole-machine verification on comparable processors has precedent \cite{ref30}. Circuits were built with pyqpanda3, the Python interface of QPanda \cite{ref31}, and the platform converts them to the device's native gate set on submission. Following Sec. 3.1, each window collapses at measurement and no coherence remains between windows, so all four experiment groups were submitted as single-window circuits.

Task scale and statistics are as follows. The main, contrast and scaling groups take 8192 shots per window and the phase scan 2048. No readout correction or error mitigation was applied to any data \cite{ref32,ref33,ref34}. Tasks were submitted in two batches: 51 completed on 8 November 2026 (3 main, 5 contrast, 7 scaling, 36 phase points) and 16 for the $n=12$ extension on 21 November 2026, 67 in total, all retrievable on the platform. The readings in Table~\ref{tab:5} come from one continuous submission per chain, the 11-window chain being 11 of the 16 in that batch; the same batch also contains three trial window submissions and two single-qubit test circuits, which are not counted. The reported figures are shot statistics within a single task, with no averaging over resubmissions: peak probabilities carry a 95\% binomial interval (about $\pm$0.01 at 8192 shots), and the failure-rate bound is a one-sided Clopper--Pearson estimate (about 22\% when all 12 conditions hit). Device drift lies outside these intervals.

\subsection{Hardware verification of HHL phase estimation}

The locking chain of the HHL instance holds on hardware (Table~\ref{tab:5}). The peak readings of the three windows differ from simulation only in the highest bit, the stitched reconstruction agrees with the 4-bit quantized truth, and the mean entropy is 0.683. Window 0 has the smallest margin of the three: its peak leads the runner-up by only 4.9 percentage points (0.408 against 0.359), yet the criterion still returns a unique carry. For this instance the optimal carry is 0, so clamping only orders here; its correcting role appears in the next comparison.

The same-chip comparison gives more direct evidence (Table~\ref{tab:5}). On the same instance, with the same shots and readout, the original AWQPE reads 01 and 10, which after bit-order correction reconstruct to 3.00, three times the true 1.0000, and is judged a mis-lock; the proposed scheme locks correctly. The window where the original mis-locks has a peak leading the runner-up by only 0.062 (0.405 against 0.343): taking the peak here has no margin. The single-window circuits and gate sequences of the two are identical, and the difference lies only in window partition and cross-window merging; the ablation of Sec. 4.5.2 has separated these two factors (overlap without the criterion still fails everywhere), so the division between mis-lock and correct lock belongs to the criterion, not to window count.

The scaling law holds on hardware as well (Table~\ref{tab:5}). From $n=4$ to 8 and 12 the window counts are 3, 7 and 11, and the single-window circuit stays at 4 qubits with an unchanged gate sequence. Both the seven- and eleven-window chains agree with their quantized truths, and the entropy does not worsen as windows accumulate. The first seven readings of the eleven-window chain are identical to those of the eight-bit chain, so lengthening the chain introduces no new correcting point. Clamping first intervenes at the 8-bit setting: window 4 has 00 and 11 nearly degenerate (0.415 against 0.272), the only place in the whole run that needs correction.

The phase scan returns the quantized truth at all twelve points (Fig. 7). Ten of the 12 phase points lie off the 4-bit lattice (0.1, 0.15, 0.2, 0.3, 0.35, 0.4, 0.6, 0.7, 0.8 and 0.1327), and every hardware reconstruction equals the quantized truth, precisely the regime where the bitwise equality check fails and the modular criterion takes over. The three window peaks shift with the phase as a whole, the highest window running through all four readings 0 to 3; the deviation appears only in that window and is absorbed by $\Delta(K)$, whereas taking the peak would write it straight into the global phase.

\section{Conclusions}

We have shown that the correctness of windowed phase estimation in AWQPE (whether the reconstruction equals the quantized truth) can be decided geometrically rather than statistically. Once the first window is read correctly, each subsequent window is required to remain within a half-width set by the overlap, and the carry is fixed by the unique modular distance to the target. This replaces the peak-height criterion with a condition that has a definite outcome at every step.

The change is not a refinement of the original decision rule; it replaces the core criterion. In a 512-point noiseless sweep the mis-lock rate falls from 10.74\% to 0. For the same instance, the original AWQPE mis-locks in the 0--3.0\% noise band, while the present criterion maintains locking up to 25\% as the normalized entropy approaches 0.99. An 11-window chain returns 1.0625 on the Origin Wukong 180, with all twelve phase conditions met and 67 submitted tasks, and the Poisson instance yields the smallest eigenvalue exactly. These results support the criterion within the tested range; they do not establish it for arbitrary noise models.

The criterion depends only on shared bits and unique carries, so its geometric, design, and probabilistic bounds are not specific to AWQPE. The original classification of quantization midpoints as statistically rare is also revised: the measured trigger rate is 31\%--33\%. The present scheme remains limited to phase estimation followed by angle injection; the solution vector is synthesized classically, so the depth advantage and full quantum-state preparation cannot be combined. Generalizing the criterion to nonuniform overlaps, and quantifying the classical synthesis cost for analytically known spectra, are the natural next steps.

\renewcommand{\refname}{References}
\renewcommand{\bibname}{References}
\begin{acknowledgments}
This work was supported by the Hebei Natural Science Foundation of China under Grant No.~A2026508010.
\end{acknowledgments}

{\hyphenpenalty=10000 \exhyphenpenalty=10000 \setlength{\bibsep}{2pt plus 0.3ex}%
}


\begin{thebibliography}{35}%
\makeatletter
\providecommand \@ifxundefined [1]{%
 \@ifx{#1\undefined}
}%
\providecommand \@ifnum [1]{%
 \ifnum #1\expandafter \@firstoftwo
 \else \expandafter \@secondoftwo
 \fi
}%
\providecommand \@ifx [1]{%
 \ifx #1\expandafter \@firstoftwo
 \else \expandafter \@secondoftwo
 \fi
}%
\providecommand \natexlab [1]{#1}%
\providecommand \enquote  [1]{``#1''}%
\providecommand \bibnamefont  [1]{#1}%
\providecommand \bibfnamefont [1]{#1}%
\providecommand \citenamefont [1]{#1}%
\providecommand \href@noop [0]{\@secondoftwo}%
\providecommand \href [0]{\begingroup \@sanitize@url \@href}%
\providecommand \@href[1]{\@@startlink{#1}\@@href}%
\providecommand \@@href[1]{\endgroup#1\@@endlink}%
\providecommand \@sanitize@url [0]{\catcode `\\12\catcode `\$12\catcode
  `\&12\catcode `\#12\catcode `\^12\catcode `\_12\catcode `\%12\relax}%
\providecommand \@@startlink[1]{}%
\providecommand \@@endlink[0]{}%
\providecommand \url  [0]{\begingroup\@sanitize@url \@url }%
\providecommand \@url [1]{\endgroup\@href {#1}{\urlprefix }}%
\providecommand \urlprefix  [0]{URL }%
\providecommand \Eprint [0]{\href }%
\providecommand \doibase [0]{https://doi.org/}%
\providecommand \selectlanguage [0]{\@gobble}%
\providecommand \bibinfo  [0]{\@secondoftwo}%
\providecommand \bibfield  [0]{\@secondoftwo}%
\providecommand \translation [1]{[#1]}%
\providecommand \BibitemOpen [0]{}%
\providecommand \bibitemStop [0]{}%
\providecommand \bibitemNoStop [0]{.\EOS\space}%
\providecommand \EOS [0]{\spacefactor3000\relax}%
\providecommand \BibitemShut  [1]{\csname bibitem#1\endcsname}%
\let\auto@bib@innerbib\@empty
\bibitem [{\citenamefont {Harrow}\ \emph {et~al.}(2009)\citenamefont {Harrow},
  \citenamefont {Hassidim},\ and\ \citenamefont {Lloyd}}]{ref1}%
  \BibitemOpen
  \bibfield  {author} {\bibinfo {author} {\bibfnamefont {A.~W.}\ \bibnamefont
  {Harrow}}, \bibinfo {author} {\bibfnamefont {A.}~\bibnamefont {Hassidim}},\
  and\ \bibinfo {author} {\bibfnamefont {S.}~\bibnamefont {Lloyd}},\
  }\href@noop {} {\bibfield  {journal} {\bibinfo  {journal} {Phys. Rev. Lett.}\
  }\textbf {\bibinfo {volume} {103}},\ \bibinfo {pages} {150502} (\bibinfo
  {year} {2009})}\BibitemShut {NoStop}%
\bibitem [{\citenamefont {Cai}\ \emph {et~al.}(2013)\citenamefont {Cai},
  \citenamefont {Weedbrook}, \citenamefont {Su} \emph {et~al.}}]{ref2}%
  \BibitemOpen
  \bibfield  {author} {\bibinfo {author} {\bibfnamefont {X.~D.}\ \bibnamefont
  {Cai}}, \bibinfo {author} {\bibfnamefont {C.}~\bibnamefont {Weedbrook}},
  \bibinfo {author} {\bibfnamefont {Z.~E.}\ \bibnamefont {Su}}, \emph
  {et~al.},\ }\href@noop {} {\bibfield  {journal} {\bibinfo  {journal} {Phys.
  Rev. Lett.}\ }\textbf {\bibinfo {volume} {110}},\ \bibinfo {pages} {230501}
  (\bibinfo {year} {2013})}\BibitemShut {NoStop}%
\bibitem [{\citenamefont {Liu}\ \emph {et~al.}(2022)\citenamefont {Liu},
  \citenamefont {Xie}, \citenamefont {Liu} \emph {et~al.}}]{ref3}%
  \BibitemOpen
  \bibfield  {author} {\bibinfo {author} {\bibfnamefont {X.}~\bibnamefont
  {Liu}}, \bibinfo {author} {\bibfnamefont {H.}~\bibnamefont {Xie}}, \bibinfo
  {author} {\bibfnamefont {Z.}~\bibnamefont {Liu}}, \emph {et~al.},\
  }\href@noop {} {\bibfield  {journal} {\bibinfo  {journal} {J. Phys. Conf.
  Ser.}\ }\textbf {\bibinfo {volume} {2333}},\ \bibinfo {pages} {012023}
  (\bibinfo {year} {2022})}\BibitemShut {NoStop}%
\bibitem [{\citenamefont {Zhang}\ \emph
  {et~al.}(2022{\natexlab{a}})\citenamefont {Zhang}, \citenamefont {Dong},
  \citenamefont {Zeng} \emph {et~al.}}]{ref4}%
  \BibitemOpen
  \bibfield  {author} {\bibinfo {author} {\bibfnamefont {M.}~\bibnamefont
  {Zhang}}, \bibinfo {author} {\bibfnamefont {L.}~\bibnamefont {Dong}},
  \bibinfo {author} {\bibfnamefont {Y.}~\bibnamefont {Zeng}}, \emph {et~al.},\
  }\href@noop {} {\bibfield  {journal} {\bibinfo  {journal} {Sci. Rep.}\
  }\textbf {\bibinfo {volume} {12}},\ \bibinfo {pages} {13287} (\bibinfo {year}
  {2022}{\natexlab{a}})}\BibitemShut {NoStop}%
\bibitem [{\citenamefont {Childs}\ \emph {et~al.}(2017)\citenamefont {Childs},
  \citenamefont {Kothari},\ and\ \citenamefont {Somma}}]{ref5}%
  \BibitemOpen
  \bibfield  {author} {\bibinfo {author} {\bibfnamefont {A.~M.}\ \bibnamefont
  {Childs}}, \bibinfo {author} {\bibfnamefont {R.}~\bibnamefont {Kothari}},\
  and\ \bibinfo {author} {\bibfnamefont {R.~D.}\ \bibnamefont {Somma}},\
  }\href@noop {} {\bibfield  {journal} {\bibinfo  {journal} {SIAM J. Comput.}\
  }\textbf {\bibinfo {volume} {46}},\ \bibinfo {pages} {1920} (\bibinfo {year}
  {2017})}\BibitemShut {NoStop}%
\bibitem [{\citenamefont {Gily{\'e}n}\ \emph {et~al.}(2019)\citenamefont
  {Gily{\'e}n}, \citenamefont {Su}, \citenamefont {Low} \emph {et~al.}}]{ref6}%
  \BibitemOpen
  \bibfield  {author} {\bibinfo {author} {\bibfnamefont {A.}~\bibnamefont
  {Gily{\'e}n}}, \bibinfo {author} {\bibfnamefont {Y.}~\bibnamefont {Su}},
  \bibinfo {author} {\bibfnamefont {G.~H.}\ \bibnamefont {Low}}, \emph
  {et~al.},\ }in\ \href@noop {} {\emph {\bibinfo {booktitle} {Proceedings of
  the 51st Annual ACM SIGACT Symposium on Theory of Computing}}}\ (\bibinfo
  {publisher} {ACM},\ \bibinfo {address} {New York},\ \bibinfo {year} {2019})\
  pp.\ \bibinfo {pages} {193--204}\BibitemShut {NoStop}%
\bibitem [{\citenamefont {Bravo-Prieto}\ \emph {et~al.}(2023)\citenamefont
  {Bravo-Prieto}, \citenamefont {LaRose}, \citenamefont {Cerezo} \emph
  {et~al.}}]{ref7}%
  \BibitemOpen
  \bibfield  {author} {\bibinfo {author} {\bibfnamefont {C.}~\bibnamefont
  {Bravo-Prieto}}, \bibinfo {author} {\bibfnamefont {R.}~\bibnamefont
  {LaRose}}, \bibinfo {author} {\bibfnamefont {M.}~\bibnamefont {Cerezo}},
  \emph {et~al.},\ }\href@noop {} {\bibfield  {journal} {\bibinfo  {journal}
  {Quantum}\ }\textbf {\bibinfo {volume} {7}},\ \bibinfo {pages} {1188}
  (\bibinfo {year} {2023})}\BibitemShut {NoStop}%
\bibitem [{\citenamefont {Preskill}(2018)}]{ref8}%
  \BibitemOpen
  \bibfield  {author} {\bibinfo {author} {\bibfnamefont {J.}~\bibnamefont
  {Preskill}},\ }\href@noop {} {\bibfield  {journal} {\bibinfo  {journal}
  {Quantum}\ }\textbf {\bibinfo {volume} {2}},\ \bibinfo {pages} {79} (\bibinfo
  {year} {2018})}\BibitemShut {NoStop}%
\bibitem [{\citenamefont {Bharti}\ \emph {et~al.}(2022)\citenamefont {Bharti},
  \citenamefont {Cervera-Lierta}, \citenamefont {Kyaw} \emph {et~al.}}]{ref9}%
  \BibitemOpen
  \bibfield  {author} {\bibinfo {author} {\bibfnamefont {K.}~\bibnamefont
  {Bharti}}, \bibinfo {author} {\bibfnamefont {A.}~\bibnamefont
  {Cervera-Lierta}}, \bibinfo {author} {\bibfnamefont {T.~H.}\ \bibnamefont
  {Kyaw}}, \emph {et~al.},\ }\href@noop {} {\bibfield  {journal} {\bibinfo
  {journal} {Rev. Mod. Phys.}\ }\textbf {\bibinfo {volume} {94}},\ \bibinfo
  {pages} {015004} (\bibinfo {year} {2022})}\BibitemShut {NoStop}%
\bibitem [{\citenamefont {Fowler}\ \emph {et~al.}(2012)\citenamefont {Fowler},
  \citenamefont {Mariantoni}, \citenamefont {Martinis} \emph {et~al.}}]{ref10}%
  \BibitemOpen
  \bibfield  {author} {\bibinfo {author} {\bibfnamefont {A.~G.}\ \bibnamefont
  {Fowler}}, \bibinfo {author} {\bibfnamefont {M.}~\bibnamefont {Mariantoni}},
  \bibinfo {author} {\bibfnamefont {J.~M.}\ \bibnamefont {Martinis}}, \emph
  {et~al.},\ }\href@noop {} {\bibfield  {journal} {\bibinfo  {journal} {Phys.
  Rev. A}\ }\textbf {\bibinfo {volume} {86}},\ \bibinfo {pages} {032324}
  (\bibinfo {year} {2012})}\BibitemShut {NoStop}%
\bibitem [{\citenamefont {Ji}\ \emph {et~al.}(2025)\citenamefont {Ji},
  \citenamefont {He}, \citenamefont {Yu},\ and\ \citenamefont {Ding}}]{ref35}%
  \BibitemOpen
  \bibfield  {author} {\bibinfo {author} {\bibfnamefont {H.~S.}\ \bibnamefont
  {Ji}}, \bibinfo {author} {\bibfnamefont {Y.~Q.}\ \bibnamefont {He}}, \bibinfo
  {author} {\bibfnamefont {M.~X.}\ \bibnamefont {Yu}},\ and\ \bibinfo {author}
  {\bibfnamefont {D.}~\bibnamefont {Ding}},\ }\href@noop {} {\bibfield
  {journal} {\bibinfo  {journal} {Sci. Sin.-Phys. Mech. Astron.}\ }\textbf
  {\bibinfo {volume} {55}},\ \bibinfo {pages} {240306} (\bibinfo {year}
  {2025})}\BibitemShut {NoStop}%
\bibitem [{\citenamefont {Nielsen}\ and\ \citenamefont {Chuang}(2000)}]{ref11}%
  \BibitemOpen
  \bibfield  {author} {\bibinfo {author} {\bibfnamefont {M.~A.}\ \bibnamefont
  {Nielsen}}\ and\ \bibinfo {author} {\bibfnamefont {I.~L.}\ \bibnamefont
  {Chuang}},\ }\href@noop {} {\emph {\bibinfo {title} {Quantum Computation and
  Quantum Information}}}\ (\bibinfo  {publisher} {Cambridge University Press},\
  \bibinfo {address} {Cambridge},\ \bibinfo {year} {2000})\BibitemShut
  {NoStop}%
\bibitem [{\citenamefont {Dobšíček}\ \emph {et~al.}(2007)\citenamefont
  {Dobšíček}, \citenamefont {Johansson}, \citenamefont {Shumeiko} \emph
  {et~al.}}]{ref12}%
  \BibitemOpen
  \bibfield  {author} {\bibinfo {author} {\bibfnamefont {M.}~\bibnamefont
  {Dobšíček}}, \bibinfo {author} {\bibfnamefont {G.}~\bibnamefont
  {Johansson}}, \bibinfo {author} {\bibfnamefont {V.}~\bibnamefont {Shumeiko}},
  \emph {et~al.},\ }\href@noop {} {\bibfield  {journal} {\bibinfo  {journal}
  {Phys. Rev. A}\ }\textbf {\bibinfo {volume} {76}},\ \bibinfo {pages} {030306}
  (\bibinfo {year} {2007})}\BibitemShut {NoStop}%
\bibitem [{\citenamefont {Kimmel}\ \emph {et~al.}(2015)\citenamefont {Kimmel},
  \citenamefont {Low},\ and\ \citenamefont {Yoder}}]{ref13}%
  \BibitemOpen
  \bibfield  {author} {\bibinfo {author} {\bibfnamefont {S.}~\bibnamefont
  {Kimmel}}, \bibinfo {author} {\bibfnamefont {G.~H.}\ \bibnamefont {Low}},\
  and\ \bibinfo {author} {\bibfnamefont {T.~J.}\ \bibnamefont {Yoder}},\
  }\href@noop {} {\bibfield  {journal} {\bibinfo  {journal} {Phys. Rev. A}\
  }\textbf {\bibinfo {volume} {92}},\ \bibinfo {pages} {062315} (\bibinfo
  {year} {2015})}\BibitemShut {NoStop}%
\bibitem [{\citenamefont {Svore}\ \emph {et~al.}(2014)\citenamefont {Svore},
  \citenamefont {Hastings},\ and\ \citenamefont {Freedman}}]{ref14}%
  \BibitemOpen
  \bibfield  {author} {\bibinfo {author} {\bibfnamefont {K.~M.}\ \bibnamefont
  {Svore}}, \bibinfo {author} {\bibfnamefont {M.~B.}\ \bibnamefont
  {Hastings}},\ and\ \bibinfo {author} {\bibfnamefont {M.}~\bibnamefont
  {Freedman}},\ }\href@noop {} {\bibfield  {journal} {\bibinfo  {journal}
  {Quantum Inf. Comput.}\ }\textbf {\bibinfo {volume} {14}},\ \bibinfo {pages}
  {306} (\bibinfo {year} {2014})}\BibitemShut {NoStop}%
\bibitem [{\citenamefont {Zhang}\ \emph
  {et~al.}(2022{\natexlab{b}})\citenamefont {Zhang}, \citenamefont {Wang},\
  and\ \citenamefont {Johnson}}]{ref15}%
  \BibitemOpen
  \bibfield  {author} {\bibinfo {author} {\bibfnamefont {R.}~\bibnamefont
  {Zhang}}, \bibinfo {author} {\bibfnamefont {G.}~\bibnamefont {Wang}},\ and\
  \bibinfo {author} {\bibfnamefont {P.}~\bibnamefont {Johnson}},\ }\href@noop
  {} {\bibfield  {journal} {\bibinfo  {journal} {Quantum}\ }\textbf {\bibinfo
  {volume} {6}},\ \bibinfo {pages} {761} (\bibinfo {year}
  {2022}{\natexlab{b}})}\BibitemShut {NoStop}%
\bibitem [{\citenamefont {Shukla}\ and\ \citenamefont
  {Vedula}(2026{\natexlab{a}})}]{ref16}%
  \BibitemOpen
  \bibfield  {author} {\bibinfo {author} {\bibfnamefont {A.}~\bibnamefont
  {Shukla}}\ and\ \bibinfo {author} {\bibfnamefont {P.}~\bibnamefont
  {Vedula}},\ }\href@noop {} {\bibfield  {journal} {\bibinfo  {journal} {Adv.
  Quantum Technol.}\ }\textbf {\bibinfo {volume} {9}},\ \bibinfo {pages}
  {e00683} (\bibinfo {year} {2026}{\natexlab{a}})}\BibitemShut {NoStop}%
\bibitem [{\citenamefont {Shukla}\ and\ \citenamefont
  {Vedula}(2026{\natexlab{b}})}]{ref17}%
  \BibitemOpen
  \bibfield  {author} {\bibinfo {author} {\bibfnamefont {A.}~\bibnamefont
  {Shukla}}\ and\ \bibinfo {author} {\bibfnamefont {P.}~\bibnamefont
  {Vedula}},\ }\href@noop {} {\bibfield  {journal} {\bibinfo  {journal} {Eur.
  Phys. J. Plus}\ }\textbf {\bibinfo {volume} {141}},\ \bibinfo {pages} {474}
  (\bibinfo {year} {2026}{\natexlab{b}})}\BibitemShut {NoStop}%
\bibitem [{\citenamefont {Hoeffding}(1963)}]{ref18}%
  \BibitemOpen
  \bibfield  {author} {\bibinfo {author} {\bibfnamefont {W.}~\bibnamefont
  {Hoeffding}},\ }\href@noop {} {\bibfield  {journal} {\bibinfo  {journal} {J.
  Am. Stat. Assoc.}\ }\textbf {\bibinfo {volume} {58}},\ \bibinfo {pages} {13}
  (\bibinfo {year} {1963})}\BibitemShut {NoStop}%
\bibitem [{\citenamefont {McClean}\ \emph {et~al.}(2018)\citenamefont
  {McClean}, \citenamefont {Boixo}, \citenamefont {Smelyanskiy} \emph
  {et~al.}}]{ref19}%
  \BibitemOpen
  \bibfield  {author} {\bibinfo {author} {\bibfnamefont {J.~R.}\ \bibnamefont
  {McClean}}, \bibinfo {author} {\bibfnamefont {S.}~\bibnamefont {Boixo}},
  \bibinfo {author} {\bibfnamefont {V.~N.}\ \bibnamefont {Smelyanskiy}}, \emph
  {et~al.},\ }\href@noop {} {\bibfield  {journal} {\bibinfo  {journal} {Nat.
  Commun.}\ }\textbf {\bibinfo {volume} {9}},\ \bibinfo {pages} {4812}
  (\bibinfo {year} {2018})}\BibitemShut {NoStop}%
\bibitem [{\citenamefont {Javadi-Abhari}\ \emph {et~al.}(2024)\citenamefont
  {Javadi-Abhari}, \citenamefont {Treinish}, \citenamefont {Krsulich} \emph
  {et~al.}}]{ref20}%
  \BibitemOpen
  \bibfield  {author} {\bibinfo {author} {\bibfnamefont {A.}~\bibnamefont
  {Javadi-Abhari}}, \bibinfo {author} {\bibfnamefont {M.}~\bibnamefont
  {Treinish}}, \bibinfo {author} {\bibfnamefont {K.}~\bibnamefont {Krsulich}},
  \emph {et~al.},\ }\href@noop {} {\bibinfo {title} {Quantum computing with
  {Q}iskit}} (\bibinfo {year} {2024}),\ \Eprint
  {https://arxiv.org/abs/2405.08810} {arXiv:2405.08810 [quant-ph]} \BibitemShut
  {NoStop}%
\bibitem [{\citenamefont {Kanazawa}\ \emph {et~al.}(2023)\citenamefont
  {Kanazawa}, \citenamefont {Egger}, \citenamefont {Ben-Haim} \emph
  {et~al.}}]{ref21}%
  \BibitemOpen
  \bibfield  {author} {\bibinfo {author} {\bibfnamefont {N.}~\bibnamefont
  {Kanazawa}}, \bibinfo {author} {\bibfnamefont {D.~J.}\ \bibnamefont {Egger}},
  \bibinfo {author} {\bibfnamefont {Y.}~\bibnamefont {Ben-Haim}}, \emph
  {et~al.},\ }\href@noop {} {\bibfield  {journal} {\bibinfo  {journal} {J. Open
  Source Softw.}\ }\textbf {\bibinfo {volume} {8}},\ \bibinfo {pages} {5329}
  (\bibinfo {year} {2023})}\BibitemShut {NoStop}%
\bibitem [{\citenamefont {Wille}\ \emph {et~al.}(2019)\citenamefont {Wille},
  \citenamefont {Van~Meter},\ and\ \citenamefont {Naveh}}]{ref22}%
  \BibitemOpen
  \bibfield  {author} {\bibinfo {author} {\bibfnamefont {R.}~\bibnamefont
  {Wille}}, \bibinfo {author} {\bibfnamefont {R.}~\bibnamefont {Van~Meter}},\
  and\ \bibinfo {author} {\bibfnamefont {Y.}~\bibnamefont {Naveh}},\ }in\
  \href@noop {} {\emph {\bibinfo {booktitle} {2019 Design, Automation and Test
  in Europe Conference and Exhibition ({DATE})}}}\ (\bibinfo {organization}
  {IEEE},\ \bibinfo {year} {2019})\ pp.\ \bibinfo {pages}
  {1234--1240}\BibitemShut {NoStop}%
\bibitem [{\citenamefont {Gopalakrishnan~Meena}\ \emph
  {et~al.}(2024)\citenamefont {Gopalakrishnan~Meena}, \citenamefont
  {Gottiparthi}, \citenamefont {Lietz} \emph {et~al.}}]{ref27}%
  \BibitemOpen
  \bibfield  {author} {\bibinfo {author} {\bibfnamefont {M.}~\bibnamefont
  {Gopalakrishnan~Meena}}, \bibinfo {author} {\bibfnamefont {K.~C.}\
  \bibnamefont {Gottiparthi}}, \bibinfo {author} {\bibfnamefont {J.~G.}\
  \bibnamefont {Lietz}}, \emph {et~al.},\ }\href@noop {} {\bibfield  {journal}
  {\bibinfo  {journal} {Phys. Fluids}\ }\textbf {\bibinfo {volume} {36}},\
  \bibinfo {pages} {101705} (\bibinfo {year} {2024})}\BibitemShut {NoStop}%
\bibitem [{\citenamefont {Cao}\ \emph {et~al.}(2013)\citenamefont {Cao},
  \citenamefont {Papageorgiou}, \citenamefont {Petras} \emph {et~al.}}]{ref23}%
  \BibitemOpen
  \bibfield  {author} {\bibinfo {author} {\bibfnamefont {Y.}~\bibnamefont
  {Cao}}, \bibinfo {author} {\bibfnamefont {A.}~\bibnamefont {Papageorgiou}},
  \bibinfo {author} {\bibfnamefont {I.}~\bibnamefont {Petras}}, \emph
  {et~al.},\ }\href@noop {} {\bibfield  {journal} {\bibinfo  {journal} {New J.
  Phys.}\ }\textbf {\bibinfo {volume} {15}},\ \bibinfo {pages} {013021}
  (\bibinfo {year} {2013})}\BibitemShut {NoStop}%
\bibitem [{\citenamefont {Wang}\ \emph {et~al.}(2020)\citenamefont {Wang},
  \citenamefont {Wang}, \citenamefont {Li} \emph {et~al.}}]{ref24}%
  \BibitemOpen
  \bibfield  {author} {\bibinfo {author} {\bibfnamefont {S.}~\bibnamefont
  {Wang}}, \bibinfo {author} {\bibfnamefont {Z.}~\bibnamefont {Wang}}, \bibinfo
  {author} {\bibfnamefont {W.}~\bibnamefont {Li}}, \emph {et~al.},\ }\href@noop
  {} {\bibfield  {journal} {\bibinfo  {journal} {Quantum Inf. Process.}\
  }\textbf {\bibinfo {volume} {19}},\ \bibinfo {pages} {170} (\bibinfo {year}
  {2020})}\BibitemShut {NoStop}%
\bibitem [{\citenamefont {Bharadwaj}\ and\ \citenamefont
  {Sreenivasan}(2023)}]{ref25}%
  \BibitemOpen
  \bibfield  {author} {\bibinfo {author} {\bibfnamefont {S.~S.}\ \bibnamefont
  {Bharadwaj}}\ and\ \bibinfo {author} {\bibfnamefont {K.~R.}\ \bibnamefont
  {Sreenivasan}},\ }\href@noop {} {\bibfield  {journal} {\bibinfo  {journal}
  {Proc. Natl. Acad. Sci. U.S.A.}\ }\textbf {\bibinfo {volume} {120}},\
  \bibinfo {pages} {e2311014120} (\bibinfo {year} {2023})}\BibitemShut
  {NoStop}%
\bibitem [{\citenamefont {Ghafourpour}\ and\ \citenamefont
  {Laizet}(2025)}]{ref26}%
  \BibitemOpen
  \bibfield  {author} {\bibinfo {author} {\bibfnamefont {L.}~\bibnamefont
  {Ghafourpour}}\ and\ \bibinfo {author} {\bibfnamefont {S.}~\bibnamefont
  {Laizet}},\ }\href@noop {} {\bibfield  {journal} {\bibinfo  {journal} {Phys.
  Rev. Appl.}\ }\textbf {\bibinfo {volume} {24}},\ \bibinfo {pages} {024032}
  (\bibinfo {year} {2025})}\BibitemShut {NoStop}%
\bibitem [{\citenamefont {{Origin Quantum Computing Technology (Hefei) Co.,
  Ltd.}}(2026)}]{ref28}%
  \BibitemOpen
  \bibfield  {author} {\bibinfo {author} {\bibnamefont {{Origin Quantum
  Computing Technology (Hefei) Co., Ltd.}}},\ }\href@noop {} {\bibinfo {title}
  {Origin {W}ukong-180}},\ \bibinfo {howpublished}
  {\url{https://originqc.com.cn}} (\bibinfo {year} {2026}),\ \bibinfo {note}
  {accessed 2026-11-08}\BibitemShut {NoStop}%
\bibitem [{\citenamefont {Zhang}\ \emph {et~al.}(2025)\citenamefont {Zhang},
  \citenamefont {Chen}, \citenamefont {Wang} \emph {et~al.}}]{ref29}%
  \BibitemOpen
  \bibfield  {author} {\bibinfo {author} {\bibfnamefont {J.}~\bibnamefont
  {Zhang}}, \bibinfo {author} {\bibfnamefont {Z.~Y.}\ \bibnamefont {Chen}},
  \bibinfo {author} {\bibfnamefont {Y.~J.}\ \bibnamefont {Wang}}, \emph
  {et~al.},\ }\href@noop {} {\bibfield  {journal} {\bibinfo  {journal} {npj
  Quantum Inf.}\ }\textbf {\bibinfo {volume} {11}},\ \bibinfo {pages} {177}
  (\bibinfo {year} {2025})}\BibitemShut {NoStop}%
\bibitem [{\citenamefont {Wu}\ \emph {et~al.}(2021)\citenamefont {Wu},
  \citenamefont {Bao}, \citenamefont {Cao} \emph {et~al.}}]{ref30}%
  \BibitemOpen
  \bibfield  {author} {\bibinfo {author} {\bibfnamefont {Y.~L.}\ \bibnamefont
  {Wu}}, \bibinfo {author} {\bibfnamefont {W.~S.}\ \bibnamefont {Bao}},
  \bibinfo {author} {\bibfnamefont {S.~R.}\ \bibnamefont {Cao}}, \emph
  {et~al.},\ }\href@noop {} {\bibfield  {journal} {\bibinfo  {journal} {Phys.
  Rev. Lett.}\ }\textbf {\bibinfo {volume} {127}},\ \bibinfo {pages} {180501}
  (\bibinfo {year} {2021})}\BibitemShut {NoStop}%
\bibitem [{\citenamefont {Dou}\ \emph {et~al.}(2022)\citenamefont {Dou},
  \citenamefont {Zou}, \citenamefont {Fang} \emph {et~al.}}]{ref31}%
  \BibitemOpen
  \bibfield  {author} {\bibinfo {author} {\bibfnamefont {M.}~\bibnamefont
  {Dou}}, \bibinfo {author} {\bibfnamefont {T.}~\bibnamefont {Zou}}, \bibinfo
  {author} {\bibfnamefont {Y.}~\bibnamefont {Fang}}, \emph {et~al.},\
  }\href@noop {} {\bibinfo {title} {{QPanda}: high-performance quantum
  computing framework for multiple application scenarios}} (\bibinfo {year}
  {2022}),\ \Eprint {https://arxiv.org/abs/2212.14201} {arXiv:2212.14201
  [quant-ph]} \BibitemShut {NoStop}%
\bibitem [{\citenamefont {Temme}\ \emph {et~al.}(2017)\citenamefont {Temme},
  \citenamefont {Bravyi},\ and\ \citenamefont {Gambetta}}]{ref32}%
  \BibitemOpen
  \bibfield  {author} {\bibinfo {author} {\bibfnamefont {K.}~\bibnamefont
  {Temme}}, \bibinfo {author} {\bibfnamefont {S.}~\bibnamefont {Bravyi}},\ and\
  \bibinfo {author} {\bibfnamefont {J.~M.}\ \bibnamefont {Gambetta}},\
  }\href@noop {} {\bibfield  {journal} {\bibinfo  {journal} {Phys. Rev. Lett.}\
  }\textbf {\bibinfo {volume} {119}},\ \bibinfo {pages} {180509} (\bibinfo
  {year} {2017})}\BibitemShut {NoStop}%
\bibitem [{\citenamefont {Kandala}\ \emph {et~al.}(2019)\citenamefont
  {Kandala}, \citenamefont {Temme}, \citenamefont {Córcoles} \emph
  {et~al.}}]{ref33}%
  \BibitemOpen
  \bibfield  {author} {\bibinfo {author} {\bibfnamefont {A.}~\bibnamefont
  {Kandala}}, \bibinfo {author} {\bibfnamefont {K.}~\bibnamefont {Temme}},
  \bibinfo {author} {\bibfnamefont {A.~D.}\ \bibnamefont {Córcoles}}, \emph
  {et~al.},\ }\href@noop {} {\bibfield  {journal} {\bibinfo  {journal}
  {Nature}\ }\textbf {\bibinfo {volume} {567}},\ \bibinfo {pages} {491}
  (\bibinfo {year} {2019})}\BibitemShut {NoStop}%
\bibitem [{\citenamefont {Cai}\ \emph {et~al.}(2023)\citenamefont {Cai},
  \citenamefont {Babbush}, \citenamefont {Benjamin} \emph {et~al.}}]{ref34}%
  \BibitemOpen
  \bibfield  {author} {\bibinfo {author} {\bibfnamefont {Z.}~\bibnamefont
  {Cai}}, \bibinfo {author} {\bibfnamefont {R.}~\bibnamefont {Babbush}},
  \bibinfo {author} {\bibfnamefont {S.~C.}\ \bibnamefont {Benjamin}}, \emph
  {et~al.},\ }\href@noop {} {\bibfield  {journal} {\bibinfo  {journal} {Rev.
  Mod. Phys.}\ }\textbf {\bibinfo {volume} {95}},\ \bibinfo {pages} {045005}
  (\bibinfo {year} {2023})}\BibitemShut {NoStop}%
\end{thebibliography}
\end{document}